\documentclass[aps,pra,twocolumn,superscriptaddress,floatfix,showkeys
]{revtex4-2}

\usepackage[T1]{fontenc}
\usepackage{graphicx}%
\usepackage{dcolumn}%
\usepackage{bm}%
\usepackage[usenames,dvipsnames]{xcolor}
\usepackage{amsmath}
\usepackage{makecell}
\usepackage{colortbl}

\usepackage[normalem]{ulem}
\newif\ifmarks \markstrue
\newif\ifwhy \whyfalse %

\begin{document}

\title{\textbf{
Classification of collision events in atomic gases: 
\\
A microscopic view of gas-phase Xe and its nuclear spin interactions
}}

\author{Perttu Hilla}
\email{perttu.hilla@oulu.fi}
\affiliation{NMR Research Unit, P.O.~Box 3000, FI-90014 University of Oulu, Finland}
\affiliation{Helmholtz-Institut Mainz, Johannes Gutenberg-Universität Mainz, 55128 Mainz, Germany}
\author{Rajgowrav Cheenikundil}%
\author{Juha Vaara}%
\affiliation{NMR Research Unit, P.O.~Box 3000, FI-90014 University of Oulu, Finland}%

\date{\today}

\begin{abstract}
\noindent Spin physics in atomic gases provides a platform for studying
basic interactions between particles.
Their high controllability has enabled applications in, \textit{e.g.}, quantum sensing,
fundamental physics, and hyperpolarization of noble-gas nuclei
via spin-exchange optical pumping for magnetic resonance spectroscopy.
The properties of atomic gases are determined by the microscopic
collision events between the atoms and the resulting spin interactions.
The collisions have conventionally been divided into two categories,
short-lived scattering events and longer-lived van der Waals (vdW) complexes.
This division does not rest on a quantitative definition of the collision types
and therefore provides no clear connection of the experimental conditions, such
as temperature and pressure, to the microscopic collisions.
Here we introduce a quantitative algorithm that classifies the
collision events in molecular dynamics simulation trajectories.
Applied to xenon gas, a prototypical and practically relevant system, the
algorithm yields four qualitatively different categories instead of the
conventional two: two-body scattering, multi-body scattering, perturbed
scattering, and vdW complexes.
We analyze the microscopic properties of each category in detail.
By combining this analysis with quantum-chemical calculations of the
spin interactions, we determine the contribution of each
category to the macroscopic nuclear magnetic resonance observables of the gas:
the $^{129}$Xe chemical shift and the frequency shift caused by the
$^{129}$Xe-$^{131}$Xe spin-spin coupling.
At 293~K and 1~atm, the vdW complexes account for only 0.4\% of the collision
events but about one third of both the chemical shift and the coupling-induced
frequency shift.
This approach connects the microscopic collision dynamics to experimentally
observable quantities and provides a foundation for modeling spin physics in
atomic gases.
\end{abstract}

\maketitle

\section{Introduction}

\noindent Gases of spin-polarized atoms are used in 
magnetic resonance applications~\cite{2002_Goodson_JMR_Nuclear_Magnetic_Resonance_of_Laser-Polarized_Noble_Gases_in_Molecules_Materials_and_Organisms,2002_Moller_MagnResonMed_MRI_of_the_Lungs_Using_Hyperpolarized_Noble_Gases},
magnetometry and atomic clocks~\cite{1972_Happer_Optical_Pumping}, and tests of fundamental 
physics~\cite{2018_Safronova_RMP_Search_for_New_Physics_with_Atoms_and_Molecules,2026_Budker_SciAdv_One_hundred_years_of_spin_Fundamental_physics_dark_matter_exotic_interactions_and_all_that}.
In these systems,
collisions between the atoms 
lead to spin polarization transfer, spin relaxation,
and shifts of
the magnetic resonance frequencies. An example is spin-exchange optical pumping (SEOP) 
\cite{Walker_Happer_RevModPhys_1997_Spin-exchange_optical_pumping_of_noble-gas_nuclei}, 
in which noble-gas nuclei are 
spin-hyperpolarized (HP) \cite{Chekmenev_2017_ChemEurJ_NMR_Hyperpolarization_Techniques_of_Gases, Eills_ChemRev_2023_Spin_Hyperpolarization_in_Modern_Magnetic_Resonance}
in collisions with optically pumped alkali-metal atoms, such as rubidium.

Xenon is a prototypical and practically important example of 
a monatomic gas.
Its stable magnetic isotopes, 
$^{129}$Xe and $^{131}$Xe with nuclear spins 
$I = 1/2$ and $I = 3/2$, respectively,
are in widespread use in different applications of magnetic resonance.
These include
materials research \cite{Raftery_AnnuRepNMRSpetrosc_2006_Xe_NMR_Spectroscopy,Weiland_2016,Wisser_2021},
biomedical sensing and imaging \cite{alb94,Cherubini_Bifone_PNMRS_2003_Hyperpolarised_xenon_in_biology,Schroder_Science_2006_Molecular_imaging_using_a_targeted_magnetic_resonance_hyperpolarized_biosensor}, magnetometry 
\cite{2019_Limes_PRA_Dipolar_and_scalar_3He-129Xe_frequency_shifts_in_stemless_cells,2026_Maldaner_PhysRevA_Towards_Noble_Gas_Quantum_Optical_Magnetometry_Using_Direct_Ultraviolet_Detection},
navigation and guidance of aircraft \cite{2010_Donley_IEEESensors_Nuclear_Magnetic_Resonance_Gyroscopes,2023_Wang_JMagnReson_Optimizing_129Xe_and_131Xe_Relaxation_in_an_NMR_Gyroscope_Using_Buffer_Gas_Pressure_and_Wall_Coating}, and search for novel physics \cite{2018_Safronova_RMP_Search_for_New_Physics_with_Atoms_and_Molecules,2019_Allmendinger_PhysRevA_Measurement_of_the_Permanent_Electric_Dipole_Moment_of_the_129Xe_Atom}. One reason for this versatility is the inertness 
of Xe atoms, which are normally not
chemically bonded to their environment, 
leaving the weaker physical and chemical
interaction effects 
easily discernible. 
Another reason is the large and polarizable
electron cloud of Xe,
which gives rise to its
unusually large nuclear magnetic resonance (NMR) chemical shift (CS) range \cite{2002_Goodson_JMR_Nuclear_Magnetic_Resonance_of_Laser-Polarized_Noble_Gases_in_Molecules_Materials_and_Organisms,Lantto_PCCP_2012_Exploring_new_129Xe_chemical_shift_ranges_in_HXeY_compounds_hydrogen_more_relativistic_than_xenon}.
Furthermore, the exceptionally long spin
relaxation time of particularly $^{129}$Xe in the gas phase~\cite{Chann_PRL_2002_129Xe-Xe_Molecular_Spin_Relaxation} and when dissolved in liquids~\cite{Moschos_Reisse_JMR_1991_Nuclear_Magnetic_Relaxation_of_Xenon-129_Dissolved_in_Organic_Solvents,Rubin_PNAS_2000_Evidence_of_nonspecific_surface_interactions_between_laser-polarized_xenon_and_myoglobin_in_solution,Cherubini_Bifone_PNMRS_2003_Hyperpolarised_xenon_in_biology,Hilla_2025_Multiscale_modelling_of_nuclear_magnetisation_dynamics_spin_relaxation_polarisation_transfer_and_chemical_exchange_in_129Xe@cryptophane(aq)_structures}
means that biological and materials NMR experiments have ample time for 
transport of the HP Xe to the sample and for
the subsequent 
data collection.
This also increases the attainable frequency 
(and therefore chemical)
resolution in the NMR spectrum, as longer relaxation times correspond to narrower spectral lines.

Xe is also one of the noble gases for which a large degree of nuclear spin polarization may be achieved by SEOP. 
This enhances the sensitivity of 
experiments by up to 5--6 orders of magnitude compared with thermal spin polarization, so that, {\em e.g.}, very small amounts of substances can be detected in (bio)chemical analyses~\cite{Pines_ProcNatlAcadSciUSA_2001_Functionalised_xenon_as_a_biosensor,Bai_AnalChem_2012_Utilizing_a_Water-Soluble_Cryptophane_with_Fast_Xenon_Exchange_Rates_for_Picomolar_Sensitivity_NMR_Measurements,2013_Schroder_PhysicaMedica_Xenon_for_NMR_biosensing_Inert_but_alert,Stevens_MRMS_2013_HyperCEST_Detection_of_a_129Xe-Based_Contrast_Agent_Composed_of_Cryptophane-A_Molecular_Cages_on_a_Bacteriophage_Scaffold,Wang_Dmochowski_ChemComm_2015_Cucurbit[6]uril_is_an_ultrasensitive_129Xe_NMR_contrast_agent} and upper bounds can be set to 
exotic
spin-dependent interactions beyond the Standard Model~\cite{bul13}. 

The gas-phase Xe NMR response is also highly sensitive to the presence of
other Xe atoms~\cite{Jameson_JChemPhys_1973_Temperature_and_density_dependence_of_129Xe_chemical_shift_in_xenon_gas,Hanni_JCP_2004_Calculation_of_binary_magnetic_properties_and_potential_energy_curve_in_xenon_dimer_Second_virial_coefficient_of_129Xe_nuclear_shielding}. 
This
has made Xe a simple prototype system for interatomic 
interaction effects on NMR properties. 
Jameson and co-workers~\cite{Jameson_JChemPhys_1970_Density_Dependence_of_129Xe_Chemical_Shifts_in_Mixtures_of_Xenon_and_Other_Gases,Jameson_JChemPhys_1973_Temperature_and_density_dependence_of_129Xe_chemical_shift_in_xenon_gas,Jameson_JChemPhys_1975_Temperature_and_density_dependence_of_129Xe_chemical_shift_in_rare_gas_mixtures,Jameson_1991_Gas-Phase_NMR_Spectroscopy} characterized, experimentally and computationally, the effect of Xe-Xe interactions on the Xe NMR frequency using the virial expansion~\cite{buc56, Jameson_1991_Gas-Phase_NMR_Spectroscopy}. 
In particular, they determined the
leading non-trivial term involving the second virial coefficient of the nuclear shielding, as a function of temperature and pressure.
This has allowed the gas-phase Xe resonance to be used as a precise frequency
reference 
and temperature control for NMR experiments \cite{Jameson_JChemPhys_1973_Temperature_and_density_dependence_of_129Xe_chemical_shift_in_xenon_gas,Weiland_2016,Wisser_2021, 2017_Virgincar_MagnResMed_Establishing_an_Accurate_Gas_Phase_Reference_Frequency_to_Quantify_129Xe_Chemical_Shifts_In_Vivo,
2006_Saunavaara_JMagnReson_Determination_of_Sample_Temperature_and_Temperature_Stability_with_129Xe_NMR,2020_Kantola_PhysChemChemPhys_Direct_Magnetic-Field_Dependence_of_NMR_Chemical_Shift}.
Xe-Xe interactions also matter for magnetometers and NMR gyroscopes that use co-located $^{129}$Xe and $^{131}$Xe as a comagnetometer pair, because frequency shifts that differ between the two isotopes, such as those caused by the Xe-Xe spin-spin coupling, 
to the polarized spins of the other isotope, appear directly as systematic errors~\cite{bul13,vaa19,2019_Limes_PRA_Dipolar_and_scalar_3He-129Xe_frequency_shifts_in_stemless_cells,2023_Tian_Measurement_The_frequency_shift_of_129Xe_and_131Xe_nuclei_in_NMR_sensors_caused_by_weak_temperature_gradients}.

Collisions between gas atoms are conventionally described by two types of events, short binary collisions and longer-lived van der Waals (vdW) molecules~\cite{Happer_1984,Walker_Happer_RevModPhys_1997_Spin-exchange_optical_pumping_of_noble-gas_nuclei}. Which type dominates the observable
spin physics
depends on the atoms and on the gas conditions~\cite{Walker_Happer_RevModPhys_1997_Spin-exchange_optical_pumping_of_noble-gas_nuclei}.
Earlier discussions of the intrinsic Xe-Xe interactions that affect 
the NMR properties of Xe
\cite{2001_Moudrakovski_JChemPhys_Gas-Phase_Nuclear_Magnetic_Relaxation_in_129Xe_Revisited,Chann_PRL_2002_129Xe-Xe_Molecular_Spin_Relaxation,2006_Berry-Pusey_PRA_Nuclear_spin_relaxation_of_129Xe_due_to_persistent_xenon_dimers,2008_Anger_Gas-phase_spin_relaxation_of_129Xe,Hanni_PCCP_2009_Pairwise_additivity_in_the_nuclear_magnetic_resonance_interactions_of_atomic_xenon,Hanni_PCCP_2011_Nuclear_spin_relaxation_due_to_chemical_shift_anisotropy_of_gas-phase_129Xe,Vaara_JCP_2013_Nuclear_spin-spin_coupling_in_a_van_der_Waals-bonded_system__Xenon_dimer}
in the gas phase involve the roles of both 
binary collisions \cite{1963_Hunt_PhysRev_Nuclear_Magnetic_Resonance_of_Xe129_in_Natural_Xenon,Jameson_JChemPhys_1973_Temperature_and_density_dependence_of_129Xe_chemical_shift_in_xenon_gas} 
and 
vdW 
molecules 
\cite{Chann_PRL_2002_129Xe-Xe_Molecular_Spin_Relaxation,2006_Berry-Pusey_PRA_Nuclear_spin_relaxation_of_129Xe_due_to_persistent_xenon_dimers}. Despite the typically much 
more numerous
occurrence of the former, the latter type of 
collision
events also plays a significant role in the NMR observables,
due to the much longer interaction time of the atoms in the vdW complexes than in the binary collisions. 
Microscopic
simulations of the SEOP process \cite{Rantaharju_PRA_2020_Polarization_transfer_in_a_spin-exchange_optical-pumping_experiment,hil26,2026_Hilla_PhysRevA_Analytical_model_for_polarization_transfer_during_gas-phase_collision_events_in_spin-exchange_optical_pumping_Spin-1-2_129Xe_versus_spin-3-2_131Xe}
have, however, implied that this overall picture of different collision events between the gas atoms
may be oversimplified, and the events conventionally termed binary collisions or vdW complexes in reality comprise qualitatively different types of events. Besides the fact that already the formation of vdW complexes requires a three-body interaction event 
\cite{Happer_1984},
several of these event types involve more than two atoms interacting simultaneously.
These findings can potentially affect the understanding and modeling of 
SEOP physics, Xe relaxation in the gas phase, and related methodological applications of gas-phase spin physics in general.

In this paper we 
examine the microscopic details of the interaction events in atomic gases, using Xe gas as the example. 
With molecular dynamics (MD)
simulations of the gas sample, 
we explore 
the qualitatively different types of collisions between the atoms. We produce a robust classification 
algorithm
of the various events that earlier have been collectively termed 
either binary collisions or vdW complexes, 
and calculate
various statistical properties and distributions
of the different event classes. The classification uses only the interatomic distances along the MD trajectory and the position of the minimum of the interatomic potential, and it involves no criteria on the event lifetimes. It therefore applies as such to any atomic gas or gas mixture, such as the alkali-metal-noble-gas mixtures of SEOP and the alkali-metal vapors of 
spin-exchange relaxation-free 
magnetometers~\cite{2002_Allred_PhysRevLett_High-Sensitivity_Atomic_Magnetometer_Unaffected_by_Spin-Exchange_Relaxation,2003_Kominis_Nature_A_Subfemtotesla_Multichannel_Atomic_Magnetometer,2005_Savukov_PhysRevLett_NMR_Detection_with_an_Atomic_Magnetometer}, in which the rates of the 
collision events govern the spin-exchange and relaxation properties of the system.

We also
investigate the effects of the different collision event categories on the Xe CS,
as well as the frequency shifts caused by interatomic spin-spin couplings~\cite{vaa19,2019_Limes_PRA_Dipolar_and_scalar_3He-129Xe_frequency_shifts_in_stemless_cells}.
We compare 
different means of computing the NMR observables either 
by (i) 
using the leading term of the virial expansion of the relevant spin interactions~\cite{buc56}, capable of covering the pair interaction contributions, 
(ii) 
via the MD-simulated radial distribution functions (RDFs)~\cite{Allen_Tildesley_2017_Computer_simulation_of_liquids}, and 
(iii)
the direct sampling of the MD trajectories, where the latter two methods naturally include the many-body effects on the atomic distribution.
Importantly, the
direct sampling 
enables the separation of
the contributions of the different collision event categories to the NMR observables.

\section{Collision events and their statistics}
\label{sec:collision_events}

\subsection{Classification algorithm}
\label{sec:classification}

\noindent Here we summarize 
the physics behind the
algorithm used to classify the collision events into four
different types. 
The classification uses only the interatomic distances along the trajectory and the position of the minimum of the interatomic potential. It involves no criteria on the event lifetimes, so that the resulting
lifetime distributions 
are an outcome of the collision dynamics and not of the classification.
The implementation of the algorithm is documented in the code repository~\cite{Hilla_2026_gaspin_GitHub}.

Collision events are sought for each atom, 
in turn selected as the ``reference atom'' 
over the entire
MD trajectory. A collision is defined to begin when another atom enters a
cutoff distance $R_c$ from the reference atom, chosen as the distance at which the RDF
reaches
unity and the spin interactions become negligible.
The collision
event lasts until the two atoms that initiated the event have separated again
beyond $R_c$. If the initiating partner leaves while other atoms remain within $R_c$, a new event begins in the same trajectory frame with one of the remaining atoms as the initiating partner, so that each frame of the reference atom belongs to at most one event. Other atoms are allowed to enter and exit the collision sphere
of radius $R_c$ 
measured from the reference atom
during the event. Distances between the reference atom and all other atoms within $R_c$
are monitored during the event.

The ``main collider'' is defined as the atom that spent the
longest time within $R_c$ from the reference atom during the event.
The reference atom and the main collider are together referred to as the ``main colliding pair''.
The other atoms are generically
referred to as ``third atoms'' or ``third bodies''.
Since every atom serves, in turn, as the reference atom, each collision is registered 
separately from the point of view of 
each individual atom, and the event counts reported below refer to these reference-atom events.
This means that, \textit{e.g.}, a two-body collision will be counted as two events.

\begin{figure*}[t]
\centering
\includegraphics[width=0.95\textwidth]{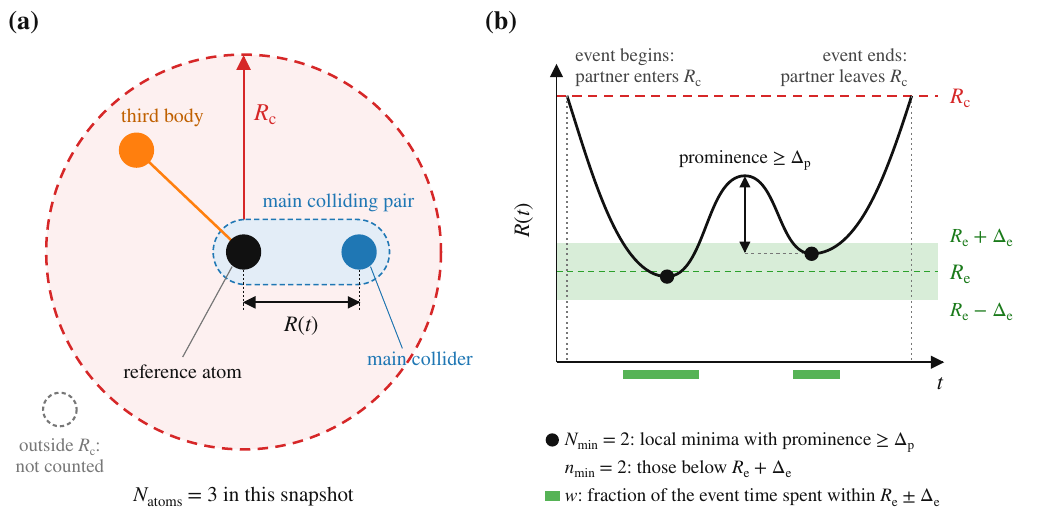}
\caption{
Schematic of the 
different definitions
in Table~\ref{tab:criteria_symbols}
used in the collision event classification. 
(a) Snapshot of an event from the point of view of the reference atom. The atoms within the cutoff distance $R_\text{c}$ (red dashed circle) take part in the event, so that here $N_\text{atoms} = 3$. The reference atom and the main collider (blue) form the main colliding pair at the distance $R(t)$. The third body (orange) is within $R_\text{c}$, while the atom outside $R_\text{c}$ is not counted.
(b) The distance $R(t)$ of the main colliding pair during an event. The event begins when the initiating partner enters $R_\text{c}$ and ends when it leaves again. Minima with a prominence
(the depth of the minimum below the lower of the two maxima that separate it from deeper minima or from the ends of the event) 
of at least $\Delta_\text{p}$ are counted in $N_\text{min}$, and those located below the 
equilibrium distance plus a tolerance, 
$R_\text{e} + \Delta_\text{e}$, are counted
in $n_\text{min}$. The fraction of the event time that $R(t)$ spends within $R_\text{e} \pm \Delta_\text{e}$ (green bars) is $w$.
}
\label{fig:collision_terms}
\end{figure*}

The resulting
collision events are then 
classified into different categories
based on the 
behavior of the
interatomic distances $R(t)$
between the main colliding pair using the following definitions.
The terms and symbols used in these definitions are summarized in Table~\ref{tab:criteria_symbols} and illustrated in Fig.~\ref{fig:collision_terms}.
\begin{table*}[t]
\setlength{\tabcolsep}{6pt}
\renewcommand{\arraystretch}{1.1}
\centering
\caption{Terms and symbols used in the collision event classification and the parameter values used for Xe 
gas
in the present work.
}
\label{tab:criteria_symbols}
\begin{tabular}{lll}
\hline
Term or symbol & Definition & Xe value \\
\hline
Reference atom & Atom from whose point of view the collision events are registered & \\
$R_c$ & Cutoff distance of the collision events & 9.0~\AA \\
Initiating partner & Atom whose entry within $R_c$ starts the event. 
The event ends when the atom leaves $R_c$ & \\
Main collider & Atom that stays longest within $R_c$ of the reference atom during the event & \\
Main colliding pair & Reference atom and main collider & \\
Third bodies & Other atoms within $R_c$ of the reference atom during the event & \\
$R_\text{e}$ & Distance of the minimum of $V(R)$ & 4.378~\AA \\
$R(t)$ & Distance between the reference atom and the main collider & \\
$N_\text{atoms}$ & Number of atoms involved in the event, including the reference atom & \\
$\Delta_\text{p}$ & Minimum prominence of the counted minima of $R(t)$ & 0.25~\AA \\
$N_\text{min}$ & Number of local minima of $R(t)$ with a prominence of at least $\Delta_\text{p}$ & \\
$\Delta_\text{e}$ & Distance tolerance around $R_\text{e}$ & 0.75~\AA \\
$n_\text{min}$ & Number of distance minima below $R_\text{e} + \Delta_\text{e}$ & \\
$w$ & Fraction of the event during which $|R(t) - R_\text{e}| \le \Delta_\text{e}$ & \\
$w_0$ & Threshold of $w$ for the vdW category & 0.75 \\
\hline
\end{tabular}
\end{table*}
The number of local minima in
$R(t)$ with a prominence, defined as the depth of the minimum below the lower of the two maxima that separate it from deeper minima or from the ends of the event, 
of at least $\Delta_\text{p}$ is counted and denoted
$N_{\text{min}}$. 
The subset of minima that are
below the minimum energy distance 
$R_\text{e}$ of the potential $V(R)$,
plus a tolerance $\Delta_\text{e}$, is identified
and 
the number of such minima is
denoted $n_{\text{min}}$.
In addition, the total number of atoms that participate in the event
is monitored and denoted $N_{\text{atoms}}$. 
Finally, the fraction of the event during which $R(t)$ lies within $\pm\Delta_\text{e}$ of $R_\text{e}$ is denoted $w$. An event with $w \ge w_0$, 
where $w_0$ is a threshold value,
is assigned to the vdW category regardless of the other criteria.
This criterion captures, \textit{e.g.}, bound pairs on nearly circular orbits, whose radial oscillations are too shallow to be resolved as minima of $R(t)$.

Using these definitions, the collision events are 
classified into four different categories based on the following criteria
and illustrated in Fig.~\ref{fig:collision_categories}:
\begin{figure*}[t]
\centering
\includegraphics[width=0.95\textwidth]{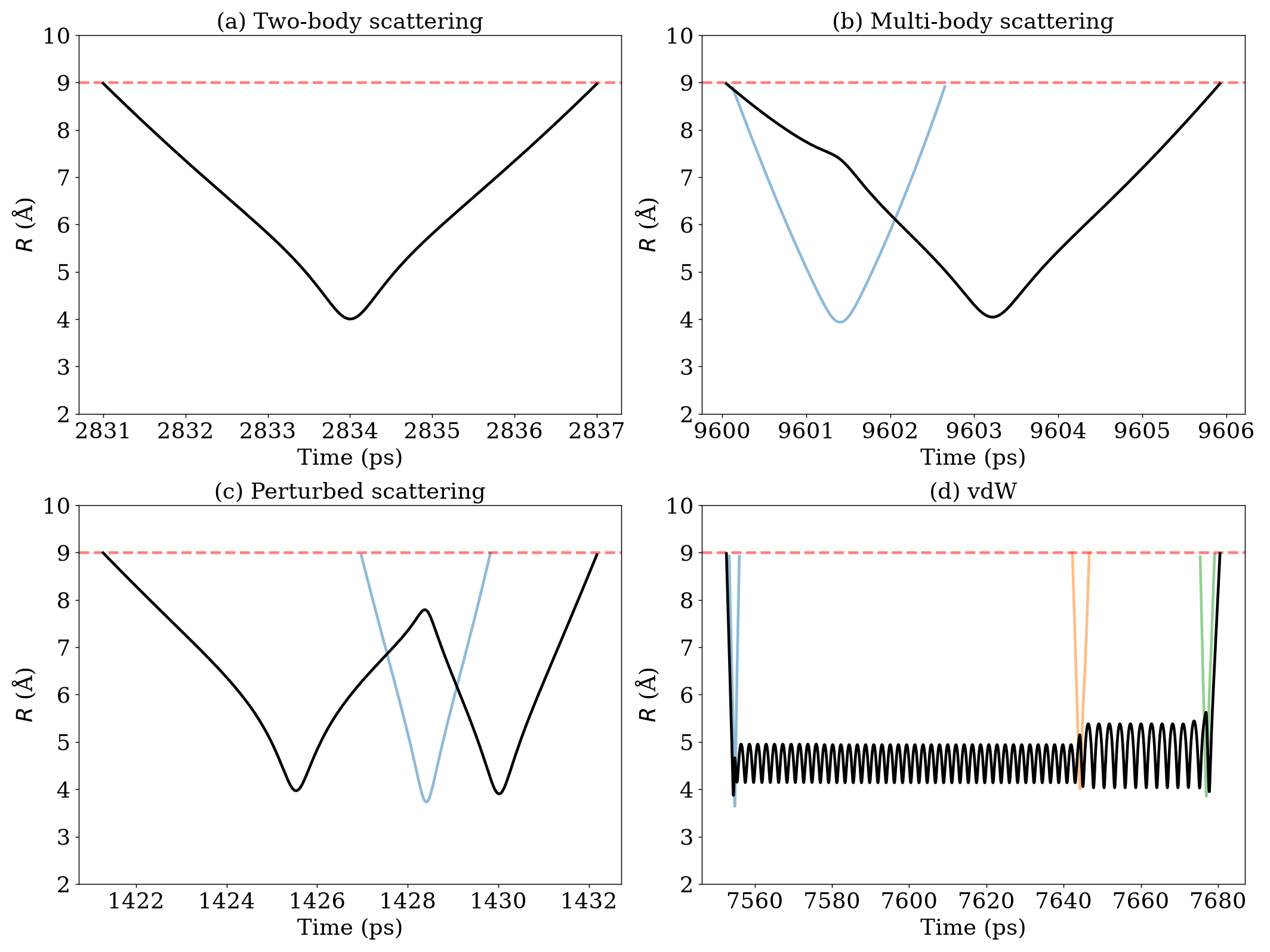}
\caption{
Illustrative examples of the four different collision event categories:
two-body scattering (TBS), multi-body scattering (MBS), perturbed scattering (PS) 
and van der Waals complex (vdW).
The distance $R(t)$ of the main colliding pair is plotted as a function of time (black line), and the colored lines are the distances from the reference atom to third bodies. 
The red horizontal dashed line indicates the cutoff distance of 9.0 \AA\
that was used to identify the collision events.
}
\label{fig:collision_categories}
\end{figure*}
\begin{itemize}
  \item \textit{Two-body scattering (TBS)}, Fig.~\ref{fig:collision_categories}a:
  $N_{\text{atoms}} = 2$ and $N_{\text{min}} \le 1$.
  Events where two atoms collide and then separate again without forming
  a bound state. No third bodies are involved in the event. 
  This category is often referred to as ``binary collisions'' or ``transient collisions'' 
  in the SEOP and gas-phase Xe NMR literature, respectively~\cite{Walker_Happer_RevModPhys_1997_Spin-exchange_optical_pumping_of_noble-gas_nuclei,2006_Berry-Pusey_PRA_Nuclear_spin_relaxation_of_129Xe_due_to_persistent_xenon_dimers}.
  \item \textit{Multi-body scattering (MBS)}, Fig.~\ref{fig:collision_categories}b:
  $N_{\text{atoms}} > 2$ and $N_{\text{min}} \le 1$.
  Events where the main pair collides and 
  then separates without forming a bound state, 
  with three or more atoms involved in the event.
  This category has not been previously distinguished in the SEOP and gas-phase Xe NMR literature.
  \item \textit{Perturbed scattering (PS)}, Fig.~\ref{fig:collision_categories}c:
  $N_{\text{min}} > 1$ and $n_{\text{min}} \leq 2$.
  Events where a two-body or multi-body scattering event takes place, but while the 
  main colliding pair is drifting apart,
  a third atom perturbs the event by bumping into one of the two atoms
  before they have fully separated. 
  This results
  in further 
  collisions
  between the main colliding pair, 
  but still without the formation
  of a bound state.
  This category has also not been previously distinguished.
  \item \textit{van der Waals complexes/molecules
  (vdW)}, Fig.~\ref{fig:collision_categories}d:
  $w \ge w_0$, or $N_{\text{min}} > 1$ and $n_{\text{min}} > 2$.
  Events where three
  or more atoms collide in such a way that one of the atoms removes excess 
  kinetic energy and
  mechanical angular momentum from a
  colliding pair of atoms, allowing them to form a bound state
  (a vdW complex)
  in the potential well of $V(R)$. The complex
  persists for a prolonged
  period of time, until a collision with a third body breaks up the complex. 
  The two atoms in the vdW complex are always the reference atom and the main collider
  (albeit very rarely
  vdW trimers can also be formed, see Fig.~\ref{fig:vdw_trimer} below).
  This category is in the
  SEOP and gas-phase Xe NMR literature most often referred to as
  vdW complexes or vdW molecules~\cite{Happer_1984,Chann_PRL_2002_129Xe-Xe_Molecular_Spin_Relaxation}.
\end{itemize}

\noindent We emphasize that 
the MBS, PS, and vdW categories all
physically involve
more than two atoms, but in practice, if 
the third body interacts with the main collider 
while still being outside the collision radius
$R_c$ from the reference atom, 
it is not counted as being involved in the event
by the present algorithm, which always considers
the events from the point of view of the reference atom.
We nevertheless choose to define the number of atoms
involved in 
each event purely based on the distance from the reference atom. 
The reason is that,
if interatomic distances 
with respect to other atoms were also considered, one would
have to repeat this procedure iteratively for 
further and further atoms that are ``in principle'' involved in the event,
which would then make the classification more complicated and
physically less intuitive.
The present definition is also the most
natural one for studying the
interatomic contributions to the spin interactions 
of the reference atom, which vanish at distances beyond $R_c$
(see Fig.~\ref{fig:property_curves} in Appendix~\ref{app:qc}).

\subsection{Statistical properties of the collision events}
\label{sec:statistics}

\noindent Once the collision event classification has been performed,
various statistical properties can be obtained for the different categories.
These include the 
total number of events, the distribution of the number
of atoms involved in the events, and the event lifetime distribution.
In addition, the following
properties can be computed for each category $c$:
the equilibrium constant,
\begin{equation}
  \label{eq:keq}
  K_c
  = \frac{[\text{Xe-Coll}^{(c)}]}{[\text{Xe-Mon}]^2}
  = \frac{\langle N_{\text{Xe-Coll}}^{(c)} \rangle}{\langle N_{\text{Xe-Mon}} \rangle^2} V,
\end{equation}
where $[\text{Xe-Coll}^{(c)}]$ and $[\text{Xe-Mon}]$ are the equilibrium
densities (concentrations) of Xe clusters belonging to collision category
$c$ and of Xe monomers 
(\textit{i.e.}, atoms not involved in any collision event), respectively.
$N_{\text{Xe-Coll}}^{(c)}$ and $N_{\text{Xe-Mon}}$ are the corresponding numbers,
$\langle \cdot \rangle$ indicates the average over the MD trajectory,
and $V$ is the volume of the simulation box.
Sometimes, such as in Eq.~(\ref{eq:average_md}) below,
it is more convenient to use the equilibrium 
population
fraction instead:
\begin{equation}
  \label{eq:feq}
  f_c
  = \frac{\langle N_{\text{ref}}^{(c)} \rangle}{N_{\text{Xe}}},
\end{equation}
where $N_{\text{Xe}}$ is the total number of Xe atoms and $N_{\text{ref}}^{(c)}$ is the number of atoms that are, as reference atoms, involved in an event of category $c$. Hence, $f_c$ is the fraction of the total atom-time 
spent in such events. Since each frame of a reference atom belongs to at most one event, the atoms are either in exactly one event or monomers, so that the fraction of monomers $f_0 = \langle N_{\text{Xe-Mon}} \rangle / N_{\text{Xe}}$ and the fractions of the categories satisfy $f_0 + \sum_c f_c = 1$.
At equilibrium, the formation and breakup rates of the complexes associated with each
collision category are equal in magnitude and denoted here
as the collision rate $k_c$.
It can be computed as the average of the positive (or negative) time derivative
of $N_{\text{Xe-Coll}}^{(c)}$, \textit{i.e.}, the formation (or breakup) 
of Xe clusters of category $c$,
over the MD trajectory:
\begin{equation}
  \label{eq:collision_rate}
  k_c
  = \left\langle \frac{d_+}{dt} N_{\text{Xe-Coll}}^{(c)} \right\rangle.
\end{equation}
Here,
$\frac{d_+}{dt}$ indicates that only the positive changes in $N_{\text{Xe-Coll}}^{(c)}$ are considered.

Together with the average spin interactions of Sec.~\ref{sec:averages}, these statistical quantities connect the microscopic properties of the gas to the macroscopic, experimentally observable quantities.

\section{Average spin interactions of the gas}
\label{sec:averages}

\noindent The average spin interactions of the gas 
are here
obtained via three routes: the virial expansion, the RDF, and the explicit average over the collision events of Sec.~\ref{sec:collision_events}.
All three routes rest on the pairwise additivity approximation (PAA)~\cite{Hanni_PCCP_2009_Pairwise_additivity_in_the_nuclear_magnetic_resonance_interactions_of_atomic_xenon}, in which a property of atom $i$ is the sum 
over
the contributions of its neighbors $j$,
\begin{equation}
  \label{eq:paa}
  A_i = A_0 + \sum_{j \neq i} \Delta A(R_{ij}).
\end{equation}
Here $A_0$ is the property of an isolated atom, and 
$\Delta A(R)$ is the change caused by a single neighbor at distance $R$, which vanishes at large $R$. 
Both the Xe CS, measured from the isolated atom, and the spin-spin coupling have $A_0 = 0$, so that Eq.~(\ref{eq:paa}) gives
\begin{equation}
  \label{eq:paa_cs_j}
  \delta_i = \sum_{j \neq i} \delta(R_{ij}), \qquad \bar{J}_i = \sum_{j \neq i} J(R_{ij})
\end{equation}
for the CS and the 
sum of the
$^{129}$Xe-$^{131}$Xe couplings 
experienced by
atom $i$. Here $\delta(R) = \sigma_0 - \sigma(R)$, with $\sigma(R)$ the $^{129}$Xe nuclear shielding of the Xe dimer and $\sigma_0$ that of the isolated atom, and $J(R)$ is the coupling in the dimer. The 
macroscopic
averages of $A_i$, $\delta_i$ and $\bar{J}_i$ over the entire
gas are denoted $A$, $\delta$ and $\bar{J}$, with the subscripts 
v (virial),
$g$ (RDF) and
MD (explicit average)
for the three routes below.

The virial expansion of a gas property $A_\text{v}$ is a power series in the gas density $\rho$~\cite{buc56}:
\begin{equation}
  A_\text{v}(\rho, T) = A_0 + A_1^{(\text{v})}(T) \rho + \ldots,
\end{equation}
where $\{A_n^\text{(v)}\}$ are the 
first, second, \textit{etc.}~virial coefficients. 
The first
coefficient $A_0$ represents the property of an isolated atom 
(non-interacting ideal gas), 
whereas the higher-order coefficients 
represent the deviation from the ideal gas behavior due to 
$n+1$-particle interactions.
In low-density gases, the second virial coefficient $A_1^{(\text{v})}(T)$ arising
from two-body interactions
is by far
the dominant correction, and is given by
\begin{equation}
  \label{eq:second_virial}
A_1^{(\text{v})}(T) = 4\pi \int_0^\infty \Delta A(R) p_{\text{B}}(R; T) R^2 \, dR,
\end{equation}
where $\Delta A(R)$ is the pair contribution in Eq.~(\ref{eq:paa}),
and
\begin{equation}
  \label{eq:boltzmann}
p_{\text{B}}(R; T) = \exp\left[-\frac{V(R)}{k_{\text{B}} T}\right]
\end{equation}
is the Boltzmann 
factor that accounts for the probability density of finding two atoms
separated by $R$ at temperature $T$.
$V(R)$ is the interatomic potential
and
$k_{\text{B}}$ the Boltzmann constant. 
Eq.~(\ref{eq:boltzmann}) essentially assumes that the
gas is composed of independent pairs of atoms,
which is a good approximation at low densities,
since interactions involving three or more atoms are relatively rare.
These many-body interactions and the corresponding higher-order
virial coefficients become increasingly important at higher
densities and eventually comparable to the two-body contribution in, 
\textit{e.g.}, the liquid phase.

Both the property curve $\Delta A(R)$ and the interatomic
potential $V(R)$ can be obtained from 
 QC calculations carried out as a function of the interatomic separation $R$, and the
resulting
virial expansion of the property up to 
pair interactions,
\begin{equation}
  \label{eq:average_virial}
  A_\text{v}(\rho, T) = A_0 + A_1^{(\text{v})}(T) \rho,
\end{equation}
can be straightforwardly
computed using this data. On the other hand, the pair
potential $V(R)$ 
can be used to perform 
MD simulations of the gas
at a given density $\rho$ and
temperature $T$. 
As discussed in Sec.~\ref{sec:collision_events}, the MD simulations account for the many-body effects (correlations) that affect the microscopic structure and dynamics of the gas.
From the MD simulation trajectory one can compute
the radial distribution function 
$g(R; \rho, T)$~\cite{Allen_Tildesley_2017_Computer_simulation_of_liquids}, which
is defined as the relative probability density of finding two atoms at
distance $R$ with respect to 
random (ideal gas) distribution corresponding to the average density $\rho$.
The average of the property $A$ obtained using the RDF
is given by
\begin{equation}
  \label{eq:average_rdf}
  A_g(\rho, T) = A_0 + A_1^{(g)}(\rho, T) \rho,
\end{equation}
where
\begin{equation}
  \label{eq:rdf_two_body}
  A_1^{(g)}(\rho, T) = 4\pi \int_0^\infty \Delta A(R) g(R; \rho, T) R^2 \, dR.
\end{equation}
Note that Eqs.~(\ref{eq:second_virial}) and (\ref{eq:rdf_two_body}) have
the same functional form and differ only in the probability density.
Hence, $p_{\text{B}}(R; T)$ and $g(R; \rho, T)$,
as well as the resulting averages $A_\text{v}$ and $A_g$, respectively, can
be compared to assess the role of many-body 
effects on the structure
of the gas and on the property of interest.
At low densities, 
which typically prevail at ambient conditions,
the two approaches are expected to yield almost identical results.
This is expected to apply particularly for interaction properties that decrease steadily with increasing interatomic distance $R$. Such properties get their largest contributions from small-distance encounters between the atoms, which are dominated by pair interactions, as opposed to many-body effects.

In addition to the RDF, MD simulations provide a third alternative that
enables a detailed microscopic view of the 
gas and its properties. 
With the collision events classified into the categories $c$ of Sec.~\ref{sec:collision_events},
the contribution of each event category
to the average property 
can be separately evaluated. At each instant, an atom is either isolated or involved in an event of exactly one category (see Sec.~\ref{sec:collision_events}). The average of $A$ over all atoms and the whole trajectory can therefore be split into the contributions of the categories,
\begin{equation}
  \label{eq:average_md}
  A_\text{MD}(\rho, T) = f_0 A_0 + \sum_c f_c \langle A_c \rangle,
\end{equation}
where $f_0$ and $f_c$ are the fractions of time that the atoms spend isolated and in events of category $c$, respectively [Eq.~(\ref{eq:feq})], and $\langle A_c \rangle$ is the average of $A_i$ over all the time that the atoms spend in events of category $c$. Each event thus contributes in proportion to its lifetime. Eq.~(\ref{eq:average_md}) is an exact decomposition of the trajectory average, as shown in Appendix~\ref{app:decomposition}.

The
spin-spin coupling $J$ is a pair property 
that decreases as a function of pair separation,
and the average coupling of a single pair of atoms 
therefore
vanishes as the size of the system grows. The
relevant
observable is instead the shift that the couplings to all neighbors cause in the resonance frequency of a given nucleus~\cite{han17, vaa19,2019_Limes_PRA_Dipolar_and_scalar_3He-129Xe_frequency_shifts_in_stemless_cells}.
Scalar couplings between 
homonuclear
spins do not shift the resonance frequency~\cite{2019_Limes_PRA_Dipolar_and_scalar_3He-129Xe_frequency_shifts_in_stemless_cells}, so only the heteronuclear $^{129}$Xe-$^{131}$Xe coupling 
can be observed.
The collision partners of each $^{129}$Xe atom change 
much faster than the inverse of the couplings.
In this fast-exchange limit, no $J$ splitting is resolved, and the $^{129}$Xe nucleus experiences the coupling averaged over its changing neighbors and their spin states. In this limit,
the $^{129}$Xe frequency is shifted by~\cite{vaa19,2019_Limes_PRA_Dipolar_and_scalar_3He-129Xe_frequency_shifts_in_stemless_cells}
\begin{equation}
  \label{eq:J_shift}
  \Delta\nu_{129} = x_{131} I_{131} P_{131} \bar{J},
\end{equation}
where $x_{131}$ is the isotopic fraction, $I_{131} = 3/2$ the spin quantum number, $P_{131} = \langle I_z \rangle / I_{131}$ the nuclear polarization of $^{131}$Xe, and $\bar{J}$ the gas average of the summed $^{129}$Xe-$^{131}$Xe coupling $\bar{J}_i$ of Eq.~(\ref{eq:paa_cs_j}).
The shift of the $^{131}$Xe frequency follows analogously, with $x_{129} I_{129} P_{129}$ in place of $x_{131} I_{131} P_{131}$. 

In the magnetometry literature, the
frequency
shift is commonly expressed through the dimensionless enhancement factor~\cite{vaa19,2019_Limes_PRA_Dipolar_and_scalar_3He-129Xe_frequency_shifts_in_stemless_cells}
\begin{equation}
  \label{eq:kappa}
  \kappa = -\frac{3\pi}{\mu_0 \hbar \gamma_{129} \gamma_{131}} \frac{\bar{J}}{\rho},
\end{equation}
where $\mu_0$ is the vacuum permeability, $\gamma_{129}$ and $\gamma_{131}$ are the gyromagnetic ratios and $\rho$ is the number density of the gas, with $\bar{J}$ in Hz. The factor $\kappa$ measures the 
effective
magnetic field caused by the spin-spin coupling relative to the classical dipolar field of the polarized $^{131}$Xe spins,
defined
so that $\kappa = 1$ would correspond to a coupling as strong as the direct magnetic interaction between the nuclei~\cite{vaa19}. This allows the two contributions to the frequency shift to be compared directly~\cite{2019_Limes_PRA_Dipolar_and_scalar_3He-129Xe_frequency_shifts_in_stemless_cells}.
Both shifts
are negligible
in thermally polarized gas, but they are relevant for HP Xe mixtures and, \textit{e.g.}, for
dual-isotope Xe comagnetometers~\cite{2010_Donley_IEEESensors_Nuclear_Magnetic_Resonance_Gyroscopes,bul13,2023_Wang_JMagnReson_Optimizing_129Xe_and_131Xe_Relaxation_in_an_NMR_Gyroscope_Using_Buffer_Gas_Pressure_and_Wall_Coating}.

\section{Computational details}
\label{sec:computational}

\noindent The interatomic potential $V(R)$ of two ground-state Xe atoms was taken from 
the high-level QC calculations of
Hellmann and co-workers~\cite{Hellmann2017}, who used the coupled-cluster (CC) method CCSD(T) with basis sets up to sextuple-zeta quality, the full counterpoise correction and extrapolation to the complete-basis-set limit, with further corrections up to CCSDTQ, and for both scalar-relativistic and spin-orbit effects.
The 
isotropic
nuclear shielding $\sigma(R)$ of the Xe dimer and the spin-spin coupling $J(R)$ of the $^{129}$Xe-$^{131}$Xe pair were obtained for 26 distances $R = 3.0$--$10.0$~\AA\ with non-relativistic CC theory, CCSD(T) for $\sigma$ and CCSD for $J$, complemented by relativistic corrections from four-component and non-relativistic DFT with the PBE50 functional. 
Further details of the
computational protocol, the calibration of the DFT functionals and the tabulated property curves are given in Appendix~\ref{app:qc}.

The MD simulations of 250 Xe atoms in a cubic box with periodic boundary conditions were carried out with the LAMMPS package~\cite{Thompson2022}, with the Xe-Xe interactions described by $V(R)$. After 
$NPT$ and subsequent $NVT$ 
equilibration at 293~K and 1.0~atm, a 50-ns 
$NVE$
production run was performed, and the atomic coordinates were recorded every 25~fs. The number density of the production run is $\rho = 2.52 \times 10^{19}$~cm$^{-3}$ (0.939~amagat, with 1~amagat $= 2.6868 \times 10^{19}$~cm$^{-3}$, the number density of an ideal gas at 273.15~K and 1~atm).
The detailed MD simulation protocol is given in Appendix~\ref{app:md}.

New in-house Python software was developed to analyze the MD trajectory
and identify 
the
collision events between the Xe atoms. The software
uses the common Python 
backend libraries
such as NumPy~\cite{Harris_etal_Nature_2020_Array_programming_with_NumPy}, 
SciPy~\cite{SciPy_2020},
Matplotlib~\cite{Hunter_CSE_2007_Matplotlib_A_2D_graphics_environment}, and
Pandas~\cite{mckinney-proc-scipy-2010},
as well as the MDAnalysis library~\cite{2011_Michaud-Agrawal_JComputChem_Software_News_and_Updates_MDAnalysis_A_Toolkit_for_the_Analysis_of_Molecular_Dynamics_Simulations} for handling the MD trajectories.
The software, \texttt{gaspin}, is openly available on GitHub~\cite{Hilla_2026_gaspin_GitHub} and archived on Zenodo~\cite{Hilla_2026_gaspin_Zenodo}.
Details of the implementation can be found directly in the code
and the corresponding documentation.
The error margins
of each quantity 
are given as the standard
errors of the mean (SEM)
using block averaging
over 61 consecutive blocks of 0.82~ns of the 50~ns production run,
where the SEM 
has reached
a plateau, indicating that the 
block averages are effectively uncorrelated.
For quantities summed over several categories, the sum was taken before the block averaging.
The exceptions are the RDF-based averages of Sec.~\ref{sec:nmr_averages}, whose SEMs are taken over four 12.5~ns segments of the trajectory, because the RDF was computed separately for each segment.

\section{Structural properties of the gas}
\label{sec:structure}

\begin{figure}[t]
\centering
\includegraphics[width=0.95\columnwidth]{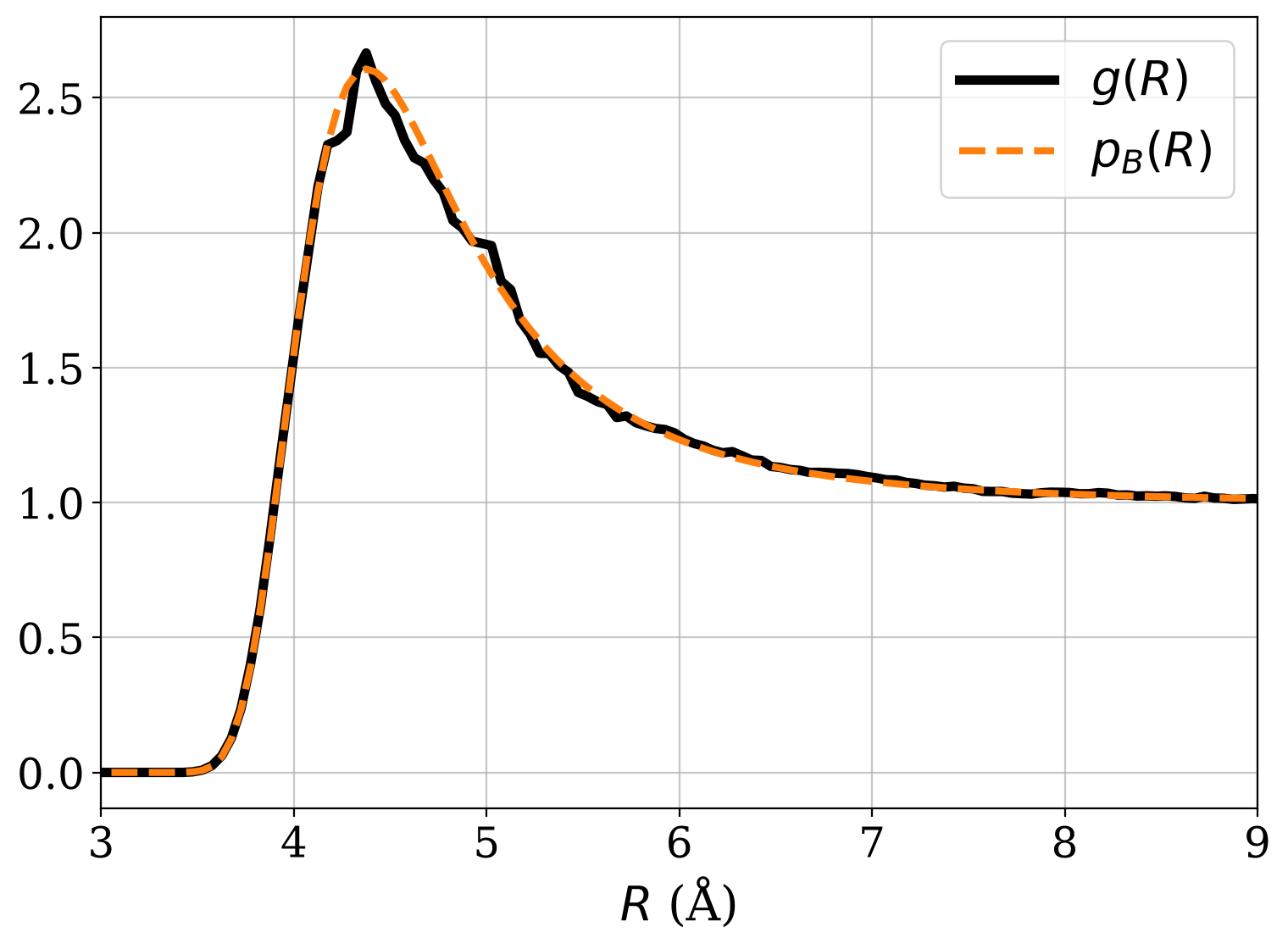}
\caption{Radial distribution function $g(R)$ between Xe atoms at 293~K and 1~atm.
The Boltzmann factor $p_{\text{B}}(R)$ is also shown for comparison.
}
\label{fig:xe_xe_rdf}
\end{figure}

\noindent Figure~\ref{fig:xe_xe_rdf} shows the RDF $g(R)$ between Xe atoms 
at 293~K and 1~atm, as
computed from the full 50-ns production MD trajectory, as well as the Boltzmann factor $p_{\text{B}}(R)$ for comparison.
The RDF shows a clear single peak at the energy minimum
of the potential, 
$R \approx 4.4$ \AA,
which corresponds to the most probable distance between two Xe atoms in the gas.
At larger distances, the RDF approaches unity, 
which it reaches at around $R = 9.0$ \AA. This, combined with the fact that
the spin interactions also become negligible at $R = 9.0$ \AA\ (see Fig.~\ref{fig:property_curves}),
justifies the choice of this distance as the cutoff for the collision event analysis.
The two curves agree within the statistical uncertainty at all distances, which implies that the
gas can be safely considered to be in the low-density limit.

\section{Statistics and details of the collision events}
\label{sec:event_statistics}

\noindent The collision event analysis of the entire 50-ns MD trajectory resulted in a total of 
241\,632 events, 
which were then classified into four different categories as described 
in Sec.~\ref{sec:collision_events}.
In the following figures, the different categories are color-coded as follows:
two-body scattering (TBS) in blue, multi-body scattering (MBS) in orange, perturbed scattering (PS) in green, and van der Waals complexes (vdW) in red.

\subsection{Total number of collision events in each category}
\begin{figure}[t]
\centering
\includegraphics[width=0.95\columnwidth]{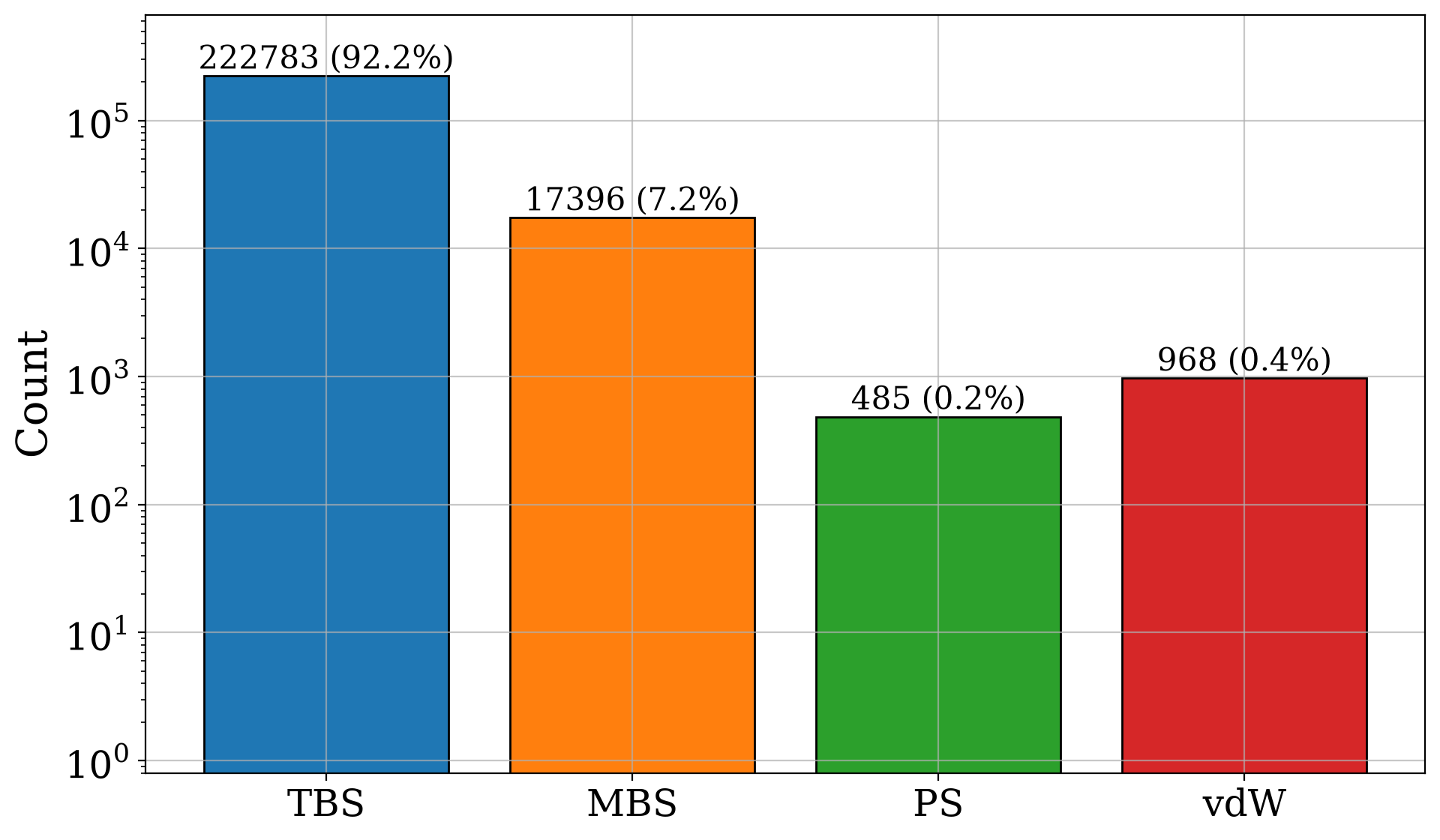}
\caption{Total number of collision events 
between Xe atoms in each 
category at 293~K and 1~atm.
Note that the $y$-axis is in logarithmic scale. 
TBS: two-body scattering, MBS: multi-body scattering, PS: perturbed scattering, vdW: van der Waals complexes.
}
\label{fig:collision_counts}
\end{figure}

\noindent The number of collision events in each 
category and
the corresponding number fractions with respect to the total number of events
are shown in Fig.~\ref{fig:collision_counts}.
The distribution is heavily dominated by the 
TBS events,
which account for 92.2\% of the total. 
The MBS events account for 7.2\% of the total,
while the PS and vdW events are relatively rare,
accounting for 0.2\% and 0.4\% of the total, respectively.
In the conventional 
collision-event classification used in the SEOP and gas-phase
Xe NMR communities,
the MBS and PS categories
are essentially absorbed into the 
TBS category---together constituting the ``binary collisions'' or ``transient collisions'' category---
as the MBS and PS categories are not distinguished at all.
Based on the results in Fig.~\ref{fig:collision_counts}, for pure Xe gas at 293~K and 1~atm,
the conventional classification 
would misclassify roughly 7\% of the
total collision events as 
being purely
two-body events, while they actually
involve three or more atoms and/or third-body perturbations.
\begin{figure*}[t]
\centering
\includegraphics[width=0.95\textwidth]{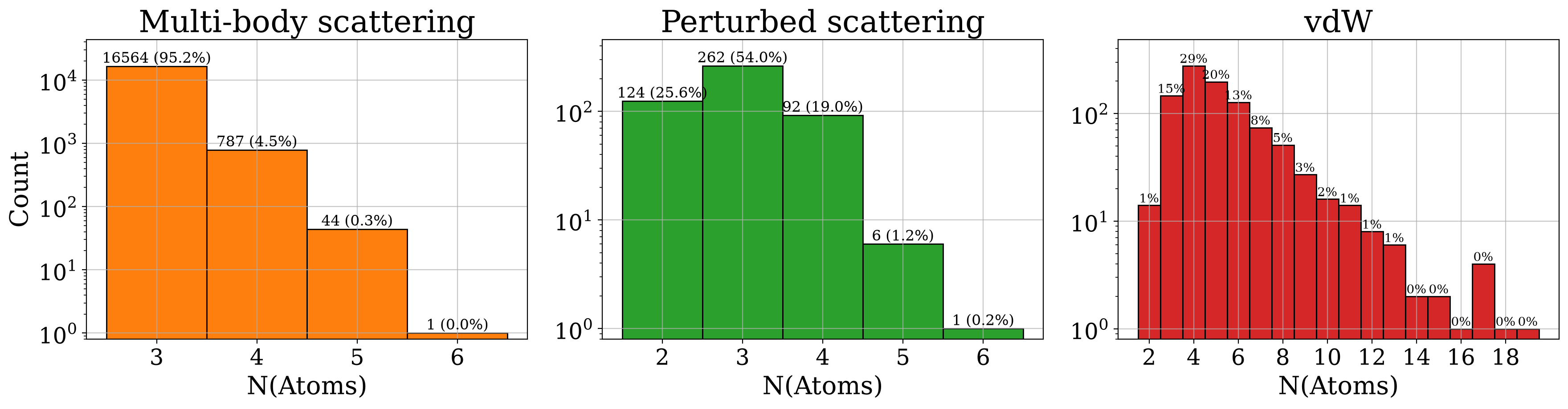}
\caption{Distribution of the number of Xe atoms involved in the collision events of the
MBS, PS and vdW categories.
Note that the $y$-axis is in logarithmic scale.
The vdW events with only two atoms involved 
represent cases
where the third body is out of the collision radius $R_c$ from the reference atom.
}
\label{fig:collision_num_atoms}
\end{figure*}

Even though the conventional classification does not 
even
attempt to
consider the microscopic details
of the collision events, 
it is still generally assumed that, in a binary/transient collision event,
only two bodies are involved and/or that there are no third-body perturbations
that would allow for more than one collision 
between the main colliding pair during the event.
The present simulations predict,
however,
that a significant fraction of the
collisions are neither purely two-body scattering nor vdW events, but 
fall into the two intermediate categories. This can potentially 
affect the validity of the
conventional classification and the resulting theoretical models based on it.

\subsection{Number of atoms involved in the collision events}
\noindent Looking more closely at the MBS, PS and vdW event categories, 
which can involve three or more atoms,
Figure~\ref{fig:collision_num_atoms} shows
the distribution of the number of atoms that participate in the 
events within these categories.
For the MBS events, the distribution is almost entirely dominated by three-body events (95.2\%),
with much smaller fractions of four- (4.5\%), five- (0.3\%) and six-body ($<$0.1\%) events.
This is expected, 
as the probability of having multiple atoms colliding simultaneously decreases with the number of atoms.
For the PS events, there is a considerable fraction (25.6\%) of
``apparent'' two-body events, 
in which the third body (or bodies)
is outside the collision 
radius $R_c$ from the reference atom.
Thus, such atoms are not counted as being involved in the
event by the present algorithm (see above).
In terms of the spin interactions of the reference atom, 
these events are comparable to the purely two-body scattering events, as the third bodies
are further than $R_c$ from the reference atom and, hence,
do not directly interact with it.
The three-body events, 
where now the third body
is within $R_c$ from the reference atom, 
are also for the PS category the most common (54.0\%).
However, as compared to the MBS category, there is a much
larger fraction of four- (19.0\%), five- (1.2\%) and six-body (0.2\%) events, 
which is because the recollisions between
the main colliding pair render the
PS events longer-lived (see Fig.~\ref{fig:collision_lifetimes} below),
thus allowing more time for third bodies to take part in the event.

For the vdW events, there is a broad distribution of the number of atoms involved
due to the substantially longer lifetimes of these events compared to the other categories.
The distribution begins from the apparent two-body events (1.5\%),
which are those where the third body (or bodies) is outside the collision radius $R_c$ from the reference atom.
The distribution then
peaks at four-body events ($\sim$29\%),
and then gradually decreases with the number of atoms, all the way up to very
long-lived events where up to 19 atoms are involved. 
In the
conventional picture 
of vdW complexes, third bodies
are only involved in the formation and breakup of the complex. 
In reality, 
most of the time
multiple third bodies interact with the vdW complex during its lifetime~\cite{Rantaharju_PRA_2020_Polarization_transfer_in_a_spin-exchange_optical-pumping_experiment,hil26}. 
However, 
we emphasize that
these third bodies usually interact with the vdW pair for only transient periods of time
and/or from relatively large distance, as they come and go into and out of the immediate surroundings of the complex.
The third-body interactions are nevertheless sufficiently strong to
be able to change the
oscillation state
and, hence, the $R(t)$ function,
of the already formed complex, as illustrated in
Fig.~\ref{fig:collision_categories}d.

For the MBS category, the number of events decreases 
exponentially
with the number of atoms involved. 
For the
PS
and vdW categories, the shape of the distribution first
increases from the apparent two-body events to the maximum, after which it
also decreases 
exponentially.

The present simulations also predict the formation of Xe$_3$ van der Waals trimers, 
where three Xe atoms form a bound state together.
\begin{figure}[t]
\centering
\includegraphics[width=0.95\columnwidth]{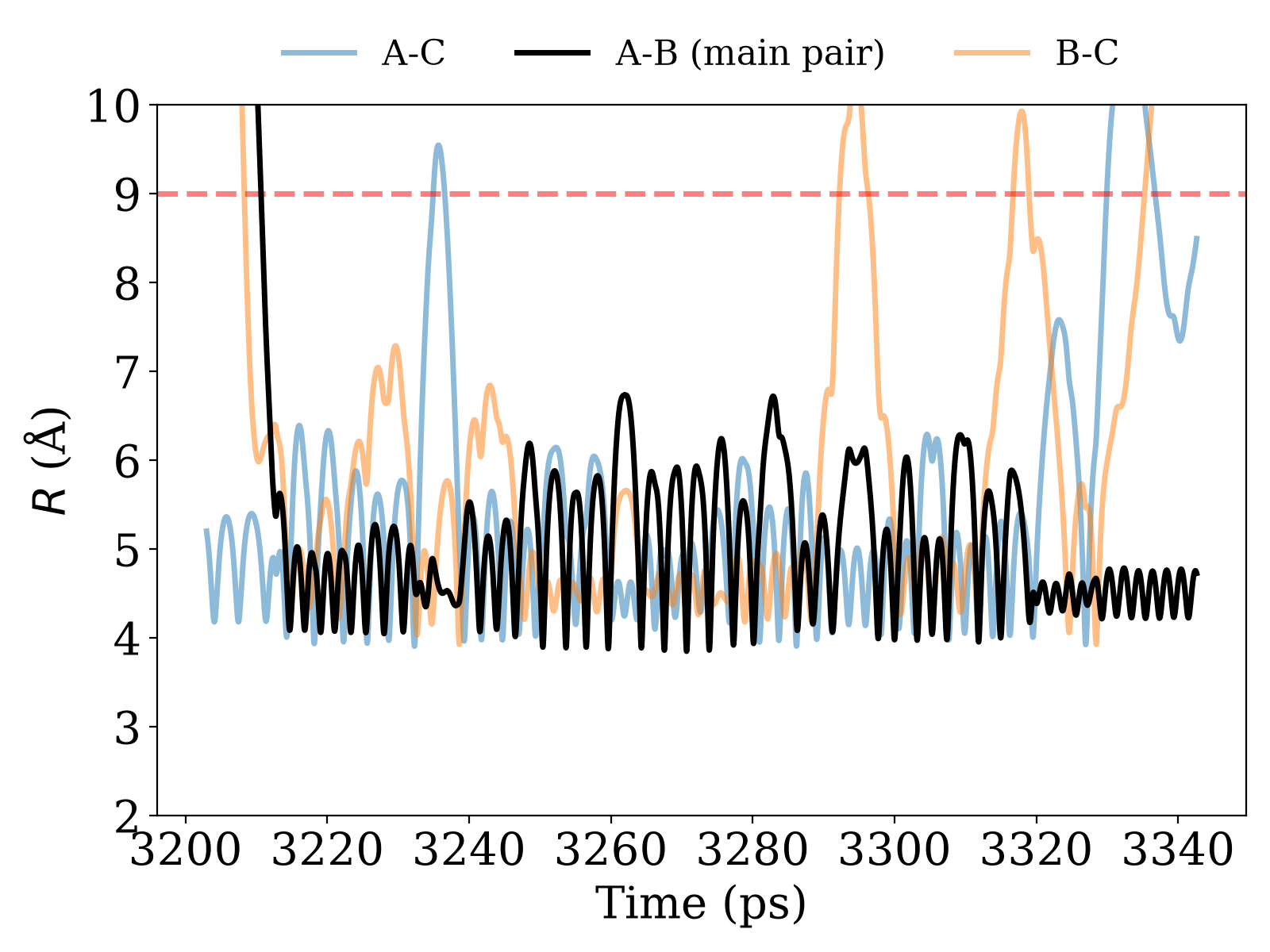}
\caption{Three interatomic distances $R(t)$ of the three atom pairs in a
van der Waals trimer event, where three Xe atoms form a bound state together.
The atoms are labeled A, B and C. The black line is the distance A--B of the pair that stays within the cutoff distance for the longest time, analogous to the main colliding pair in Fig.~\ref{fig:collision_categories}. The blue and orange lines are the distances A--C and B--C of the third atom C to the two atoms of this pair, as indicated in the legend. 
The red horizontal dashed line indicates the cutoff distance of 9.0 \AA.
}
\label{fig:vdw_trimer}
\end{figure}
\begin{figure*}[t]
\centering
\includegraphics[width=0.95\textwidth]{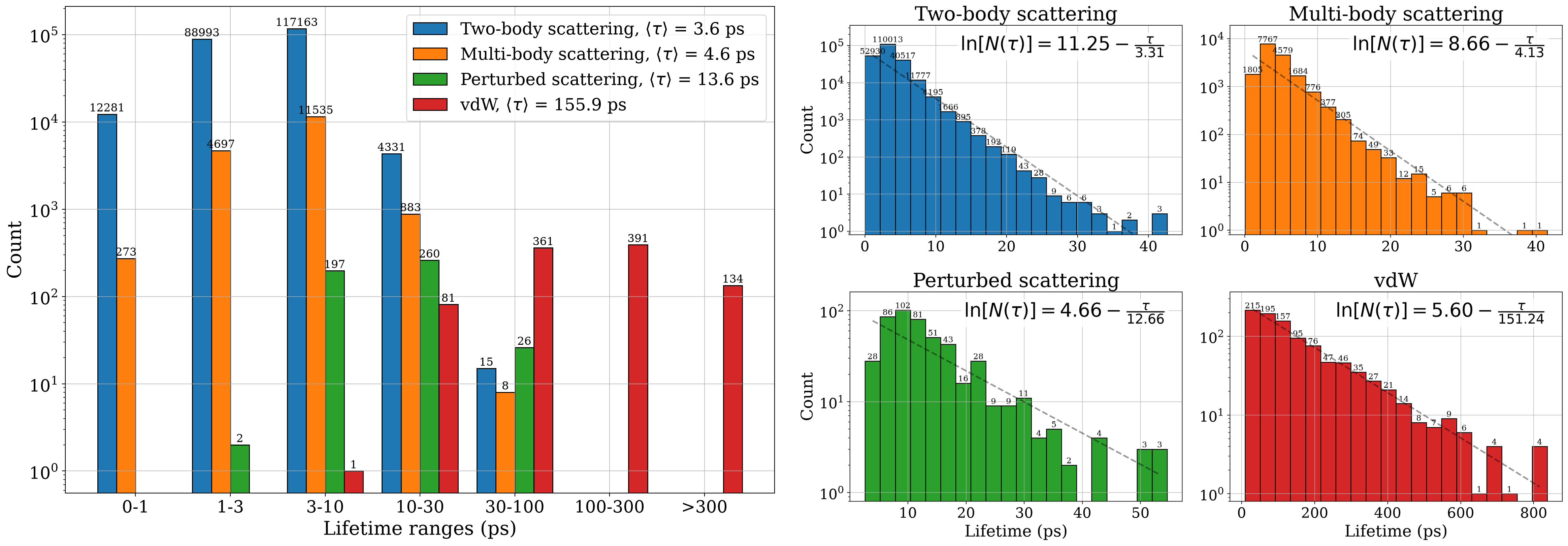}
\caption{
(Left)
Lifetime distribution 
and the average lifetime $\langle \tau \rangle$ 
for each collision event category.  
(Right)
Linear fits to the
logarithmic data of the form $\ln\big[N(\tau)\big] = A - \frac{\tau}{\langle \tau \rangle}$
in each category.}

\label{fig:collision_lifetimes}
\end{figure*}
About 35 events (depending on how exactly the trimer is defined) with three or more atoms bound together and lasting at least 5~ps were observed during the 50-ns simulation.
The trimers are
relatively rare, since the total number of vdW events is 968, which corresponds to roughly 480 dimers because each dimer is registered from the point of view of both of its atoms.
Figure~\ref{fig:vdw_trimer} shows an example of such a trimer, which is formed when two vdW dimers collide and one of the four atoms escapes. The resulting three-body oscillations in the
interatomic distances are highly irregular
as compared to the clean two-body oscillations
in the vdW dimer in Fig.~\ref{fig:collision_categories}d.
This is a consequence of the generally
chaotic nature of 
$N$-body systems.
The trimer almost breaks up at three different occasions during the event, when one atom moves beyond the cutoff distance from one of its two partners.
It finally breaks up spontaneously after a lifetime of around 120~ps, leaving a conventional vdW dimer behind.

\subsection{Lifetime distribution of the collision events}
\label{sec:lifetimes}
\noindent Figure~\ref{fig:collision_lifetimes} shows the 
lifetime distribution $N(\tau)$
and the average lifetime $\langle \tau \rangle$
for all collision event categories.
On the left, the different categories are compared, and on the right,
a more detailed view of the distribution for each category is shown
with a linear fit of the form 
$\ln\big[N(\tau)\big] = A - \frac{\tau}{\langle \tau \rangle}$ to the logarithmic data.
Note that the present collision event classification algorithm does not
involve any explicit lifetime-based criteria, 
so the distributions are purely a result of the
qualitative features of the
collision trajectories within each category.

Looking at the general features on the left panel,
the distributions start from a small number of
short-lived events 
(as compared to the average lifetime of that category), shown
in the legend,
then 
go through a maximum
and then again decrease with increasing lifetime. Note that the lifetime ranges
represented by the bars
of the left panel widen with increasing lifetime, so that the 
apparent
positions of the maxima there are partly 
affected by
the bin widths. The most probable lifetimes given below are therefore read from the equal-width histograms in the right panel.
The distributions for the TBS (blue) and MBS (orange) events
have a relatively similar shape, with average lifetimes of 3.6 ps and 4.6 ps, respectively.
Both categories contain very short-lived events where the involved
atoms merely pass each other
within the collision radius of 9.0 \AA\ without 
interacting strongly.
The most probable lifetimes for both TBS and MBS
events are about 2$-$4~ps, 
whereas the longest-lived 
events have extended lifetimes of up to 30$-$100 ps.
The distribution for the PS events (green) is shifted towards
longer lifetimes as compared to the TBS and MBS categories.
Only a few short-lived PS events of 1$-$3 ps are observed,
with the most probable lifetimes being about 8$-$10~ps, and the
longest-lived events falling between 30$-$100 ps.
The average lifetime of the PS events is 13.6 ps.
The vdW events (red) constitute clearly the longest-lived category,
with the distribution shifted towards even longer lifetimes
compared to the other categories. The distribution starts
from 3$-$10 ps, decreases from there onwards,
and extends 
up to lifetimes of 300 ps or more,
with an average lifetime of 155.9 ps.
A substantial fraction (14\%) of vdW events have lifetimes of
more than 300 ps, with the longest-lived event
observed in the present simulations having a lifetime of around 0.8 ns.

The simulations clearly reproduce the 
physical expectation that the probability of the events
must approach zero at the limits of zero and infinitely long lifetime.
These results are in contrast
to the commonly assumed
simple exponential lifetime distribution
(linear in the logarithmic scale)
in the atomic gas-phase NMR and SEOP literature~\cite{Happer_1984},
which would correspond to a monotonically decreasing distribution 
with the maximum at zero lifetime.
However, looking at the detailed lifetime distribution 
and the linear fit thereto in the 
right-hand-side panels of
Fig.~\ref{fig:collision_lifetimes}
we see that, beyond the maximum, the exponential 
distribution is a relatively good approximation,
seen in the fact that
the logarithmic distributions are roughly linear.
This is because the peaks of the distributions 
always occur at very short lifetimes such that the
initial non-exponential deviation does not have a large
impact on the overall distribution.
Particularly for the vdW events this is clearly the case
because the span of different lifetimes is very 
broad and the small
non-exponential deviation is 
easily
hidden in the first bin of the histogram.
However, the average lifetimes obtained from the linear fits do
indicate that the distributions are not purely exponential, as they
deviate somewhat from the actual average lifetimes computed directly from the data, albeit with some uncertainty due to the finite amount of
data affecting the accuracy of the fits.

\subsection{Equilibrium statistical properties}
\noindent Table~\ref{tab:collision_stats} summarizes the statistics of the collision events: the number of events $N_\text{events}$, the average lifetime $\langle \tau \rangle$, the average number of atoms involved $\langle N_\text{atoms} \rangle$ and the average 
interatomic
distance of the main colliding pair $\langle R \rangle$, as well as the equilibrium fraction $f_c$, equilibrium constant $K_c$ and collision rate $k_c$ as
defined in Eqs.~(\ref{eq:feq}), (\ref{eq:keq}) and (\ref{eq:collision_rate}), respectively,
for each of the four 
collision event
categories. In addition, the sum over the three scattering categories
is shown as the scattering (S) category, and the sum over all
categories 
as the all-events row.
Because each frame of a reference atom belongs to at most one event, $N_\text{events}$, $f_c$, $K_c$ and $k_c$ are additive over the categories, whereas $\langle \tau \rangle$, $\langle N_\text{atoms} \rangle$ and $\langle R \rangle$ of the 
combination
categories (S and ``All events'') are averages over their events.
\begin{table*}[t]
\setlength{\tabcolsep}{11pt} %
\renewcommand{\arraystretch}{1.1}
\centering
\caption{%
Number of events $N_\text{events}$, average lifetime $\langle \tau \rangle$, average number of atoms involved $\langle N_\text{atoms} \rangle$ and average 
interatomic
distance of the main colliding pair $\langle R \rangle$ (averaged over both time in each event and then over the events) for each collision event category at 293~K and 1~atm, together with
the equilibrium fraction $f_c$, equilibrium constant $K_c$ and collision rate $k_c$,
as defined in Eqs.~(\ref{eq:feq}), (\ref{eq:keq}) and (\ref{eq:collision_rate}), respectively.
The SEMs of $f_c$, $K_c$ and $k_c$ from blocks of 0.82~ns (Sec.~\ref{sec:computational}) are given in units of the last digit in parentheses.
}
\label{tab:collision_stats}
\begin{tabular}{lccccccc}
\hline
Category & $N_\text{events}$ & $\langle \tau \rangle$ (ps) & $\langle N_\text{atoms} \rangle$ & $\langle R \rangle$ (\AA) & $f_c$ (\%) & $K_c$ (Å$^3$) & $k_c$ ($10^{29}$ s$^{-1}$ cm$^{-3}$) \\
\hline
TBS$^a$      & 222\,783 & 3.6 & 2.00 & 7.27 & 6.40(2) & 1568(6) & 2.205(6) \\
MBS$^b$      & 17\,396 & 4.6 & 3.05 & 7.00 & 0.643(9) & 214(4) & 0.212(3) \\
PS$^c$       & 485 & 13.6 & 2.96 & 6.85 & 0.053(5) & 14.0(12) & 0.0056(4) \\ \hline
S$^d$        & 240\,664 & 3.7 & 2.08 & 7.25 & 7.09(3) & 1795(8) & 2.423(7)
\\
vdW      & 968 & 155.9 & 5.33 & 5.32 & 1.21(10) & 280(30) & 0.0066(4) \\ \hline
All events$^e$      & 241\,632 & 4.3 & 2.09 & 7.24 & 8.30(10) & 2080(30) & 2.430(7) \\
Monomers & - & - & - & - & 91.70(10) & - & - \\
\hline
\end{tabular}
\begin{flushleft}
\footnotesize
$^a$ Two-body scattering.
$^b$ Multi-body scattering.
$^c$ Perturbed scattering.
$^d$ 
Calculated over all events in the scattering
category, \textit{i.e.}, the 
TBS, MBS and PS categories. 
$^e$ 
Calculated over all
categories. 
\end{flushleft}
\end{table*}

The average distance $\langle R \rangle$ of the main colliding pair is 7.27~\AA\ for the TBS events. 
The MBS and PS events have slightly smaller averages of 7.00 and 6.85~\AA,
whereas the
vdW events have $\langle R \rangle = 5.32$~\AA, much closer to the potential energy minimum at $R_\text{e} = 4.378$~\AA. 
The fact that $\langle R \rangle > R_\text{e}$ for the vdW events is consistent with the 
asymmetric shape of the potential well, with the
inner side being more repulsive than the outer side is attractive \cite{Hellmann2017}, so that the bound pair spends more time at distances above $R_\text{e}$ than below it.
The shorter distances of the vdW events 
correspond to, in the participating Xe atoms, the largest spin interactions, as discussed below.

Since the equilibrium fraction and equilibrium constant are
closely related to each other (one or the other is more convenient to use in different contexts), 
they show the same trend going from the two-body scattering to the multi-body and perturbed scattering categories:
The TBS events are the most common, with a total of
$f_c = 6.40\%$ of the Xe atoms being involved in such events
at any given time. For the MBS events, $f_c$ is much smaller
at 0.64\%, and for the PS events, it is even smaller at 0.05\%.
This is again 
understood by the fact that increasing the number of atoms involved in the
event decreases the probability of the event occurring. 
The total equilibrium fraction of scattering events is 7.09\%.
The vdW events have $f_c = 1.21\%$, which is about twice that of the MBS category. 
Taken together, these results indicate that roughly 8.3\% of the Xe atoms at the present
simulation conditions (293 K and 1 atm) are involved in 
some kind of 
interaction event at any given time, as defined by the present algorithm and cutoff distance of 9.0 \AA,
while the remaining 91.7\% are monomers.

An 
important
observation is that the difference in the equilibrium fraction $f_c$ between the
scattering and vdW categories is not nearly as large as the difference
in the total number of events in these categories, which is more
than two orders of magnitude.
This is because the scattering events are 
on average
much shorter-lived than the vdW events, and $f_c$ is proportional to the product $N_\text{events} \langle \tau \rangle$.
This means that, although there are many
more scattering events in total, 
their contribution to the equilibrium 
(and therefore macroscopic)
behavior of the gas is not 
as overwhelming as their 
number
would suggest.
This is the case particularly for the NMR properties of the gas, 
as shown below.

The collision rates $k_c$ show a similar trend as the 
$f_c$ and $K_c$ values, 
with the TBS events
having by far the highest collision rate, followed by the
MBS and PS events with $k_c$ values that are
roughly one and three
orders of magnitude smaller, respectively. 
The collision rate of vdW events is also more than two
orders of magnitude smaller than that of the 
TBS events.
In contrast to $K_c$ and $f_c$, which
have values of the same order of magnitude for the vdW and MBS categories, 
$k_c$ of 
vdW events is not at all comparable to that of the MBS events, but is instead
rather close to that of the PS events.
This is because the formation and breakup of vdW complexes 
necessitates 
relatively rare collisions with third bodies
where a right amount of
energy and mechanical angular momentum are taken away or provided.

\section{Average NMR properties}
\label{sec:nmr_averages}

\noindent Finally, let us look at the average NMR properties of the Xe gas at the present simulation conditions using the three different methods---virial expansion, RDF-based averaging and explicit MD trajectory averaging---described in Sec.~\ref{sec:averages} and given by Eqs.~(\ref{eq:average_virial}), (\ref{eq:average_rdf}) and (\ref{eq:average_md}), respectively.

The virial expansion approach with the interatomic potential from Ref.~\cite{Hellmann2017} and the presently computed NMR property curves (see Appendix~\ref{app:qc}) yield an average CS 
$\delta_\text{v} = 0.561$ ppm
and summed $^{129}$Xe-$^{131}$Xe coupling 
$\bar{J}_\text{v} = -0.198$~Hz for the gas.
At the simulated number density $\rho = 2.52 \times 10^{19}$~cm$^{-3}$,
Eq.~(\ref{eq:kappa}) converts $\bar{J}_\text{v}$ into the enhancement factor $\kappa = -0.34$ for the $^{129}$Xe-$^{131}$Xe pair. This value is close to $\kappa = -0.352$ to $-0.342$ at 80--120~$^\circ$C, which 
was
estimated in Ref.~\cite{vaa19} from the $J(R)$ curve of Ref.~\cite{Vaara_JCP_2013_Nuclear_spin-spin_coupling_in_a_van_der_Waals-bonded_system__Xenon_dimer} and the potential of Ref.~\cite{Hanni_JCP_2004_Calculation_of_binary_magnetic_properties_and_potential_energy_curve_in_xenon_dimer_Second_virial_coefficient_of_129Xe_nuclear_shielding}. The $^{129}$Xe-$^{131}$Xe coupling is thus about 30 times stronger than the $^3$He-$^{129}$Xe coupling, for which experiment gives $\kappa = -0.011 \pm 0.001$ at 120~$^\circ$C~\cite{2019_Limes_PRA_Dipolar_and_scalar_3He-129Xe_frequency_shifts_in_stemless_cells}.
Alternatively, the RDF-based averaging using the RDF shown in Fig.~\ref{fig:xe_xe_rdf} 
leads to $\delta_g = (0.56 \pm 0.03)$~ppm and $\bar{J}_g = (-0.197 \pm 0.007)$~Hz.
These
uncertainties are SEMs over four 12.5~ns segments of the trajectory, for each of which the RDF was computed separately. The virial expansion and RDF-based averages
are
therefore
in excellent agreement, with the differences in $\delta$ and $\bar{J}$ being only about 1\%, both well within the SEM.
This is expected, as the simulation conditions represent a
relatively low-density gas 
(see Fig.~\ref{fig:xe_xe_rdf} and related discussion above), 
where the virial expansion is expected to be accurate.
The present simulations provide a direct test for the use
of the virial expansion for computing spin interactions in 
atomic gases,
and the results obtained here 
support
its validity in low-density gases.

Normalized to
unit density, the 
above-mentioned CS
averages correspond to 0.599~ppm/amagat (virial) and 0.59~ppm/amagat (RDF), which are 9.6\% and 9\% above the experimental value of 0.547~ppm/amagat at 292.3~K, the mean kinetic temperature of the trajectory, evaluated from the temperature polynomial fitted by Jameson \textit{et al.}~\cite{Jameson_JChemPhys_1973_Temperature_and_density_dependence_of_129Xe_chemical_shift_in_xenon_gas}. 
The deviation most likely stems from the basis-set superposition error of the QC shielding curve (see Appendix~\ref{app:qc}),
and is therefore not related to the collision event classification, which depends
only on the interatomic potential and the MD trajectory.

Let us now compare the above 
averages, which
do not distinguish between the different collision event categories, 
to those
computed by explicitly averaging over the events in the different categories $c$ 
using Eq.~(\ref{eq:average_md}).
Table~\ref{tab:nmr_averages} shows the results for $\langle \delta_c \rangle$ and $\langle \bar{J}_c \rangle$ for each category, as well as the contributions to
and the value of the population-weighted (macroscopically observable) average over all categories.

\begin{table*}[t]
\setlength{\tabcolsep}{27pt}
\renewcommand{\arraystretch}{1.1}
\centering
\caption{Average CS ($\delta_c$) and summed $^{129}$Xe-$^{131}$Xe spin-spin coupling ($\bar{J}_c$) of the Xe gas at
293 K and 1 atm for each collision event category
as obtained by direct sampling of the properties from the trajectories,
as well as the overall population-weighted average over all categories.
The SEMs from blocks of 0.82~ns (Sec.~\ref{sec:computational}) are given in units of the last digit in parentheses.
}
\label{tab:nmr_averages}
\begin{tabular}{lcccc}
\hline
Category & $\langle \delta_c \rangle$ (ppm) & $\langle \bar{J}_c \rangle$ (Hz) & $f_c \langle \delta_c \rangle$ (ppm) & $f_c \langle \bar{J}_c \rangle$ (Hz) \\
\hline
TBS      & 4.820(14) & $-1.791(7)$ & 0.3084(11) & $-0.1146(5)$ \\
MBS      & 6.47(7) & $-2.35(3)$ & 0.0416(7) & $-0.0151(3)$ \\
PS       & 6.1(3) & $-2.16$$(9)$ & 0.0032(3) & $-0.00114(10)$ \\
vdW      & 16.7(5) & $-5.47(16)$ & 0.20(2) & $-0.066(7)$ \\
\hline
All      & 6.7(2)$^a$ & $-2.37(6)$$^a$ & 0.56(2)$^b$ & $-0.197(7)$$^b$
\end{tabular}
\begin{flushleft}
\footnotesize{
$^a$ Time-weighted average over the events of all categories, $\sum_c f_c \langle A_c \rangle / \sum_c f_c$.
$^b$ Sum over all categories 
[Eq.~(\ref{eq:average_md})].
}
\end{flushleft}
\end{table*}
Looking first at the values at the bottom right of the table, we see that the population-weighted average gives 
$\delta_\text{MD} = (0.56 \pm 0.02)$~ppm and $\bar{J}_\text{MD} = (-0.197 \pm 0.007)$~Hz.
These values are in excellent agreement with the virial expansion and RDF-based averages of $\delta_\text{v} = 0.561$~ppm and $\bar{J}_\text{v} = -0.198$~Hz, and $\delta_g = 0.56$~ppm and $\bar{J}_g = -0.197$~Hz, respectively.
In particular, at the limit of infinite sampling and zero statistical error, the RDF-based and explicitly computed averages should be identical, as they are based on the same underlying MD trajectory data, apart from the contribution of the distances between $R_\text{c}$ and 10~\AA, which the explicit averages do not include and which is below 0.1\%. 

Rows 1$-$4 of Table~\ref{tab:nmr_averages} show the contributions of the different collision categories. Starting from the second column,
the $\langle \delta_c \rangle$ values of the Xe atoms involved in the four categories are 4.82, 6.47, 6.1 and 16.7~ppm for the TBS, MBS, PS and vdW categories, respectively. The averages increase from the TBS to the vdW category, with the MBS and PS values close to each other.
This is because the number of atoms involved in the events increases, and the average interatomic distance between the atoms decreases, as going from the TBS to the vdW category 
(see Table~\ref{tab:collision_stats}).
In
the pairwise additivity approximation of the CS~\cite{Hanni_PCCP_2009_Pairwise_additivity_in_the_nuclear_magnetic_resonance_interactions_of_atomic_xenon} and 
according to
the $\delta(R)$ curve shown in Fig.~\ref{fig:property_curves}, both of these factors increase $\langle \delta_c \rangle$.
Similarly, the average summed spin-spin coupling $\langle \bar{J}_c \rangle$ shows a clear trend of increasing magnitude with values of $-1.79$, $-2.35$, $-2.16$ and $-5.47$ Hz for the TBS, MBS, PS and vdW categories, respectively.
The vdW complexes thus carry an average summed coupling of $-5.5$~Hz, although the two Xe atoms are not chemically bonded. This is comparable in magnitude to the couplings between protons connected by covalent bonds in organic molecules, which are usually in the range of 0$-$10~Hz. 

Taking into account the equilibrium fractions $f_c$ in Table~\ref{tab:collision_stats}, the contribution of each category (columns four and five) to the population-weighted average changes drastically from the pure event averages (columns two and three).
For the CS, the
TBS category that has the highest equilibrium fraction has consequently the largest contribution of 0.308 ppm, followed by small contributions of 0.042 ppm and 0.003 ppm from the MBS and PS categories whose equilibrium fractions are much smaller.
In contrast, the vdW category that has a much smaller 
$f_c$ than the TBS category, 
but on the other hand a much higher $\langle \delta_c \rangle$,
gives a contribution of 0.20~ppm, which is about two thirds of that of the TBS category.
The contributions to the spin-spin coupling 
follow a very similar trend and
are $-0.115$, $-0.015$, $-0.001$ and $-0.066$ Hz for the TBS, MBS, PS and vdW categories, respectively, with the vdW events contributing more than half of that of the TBS events.
These results highlight the fact that, even though the vdW events are relatively rare, they can have a significant impact on the NMR properties of the gas.

Overall, the present results imply the following:
\begin{itemize}
\item For applications where it is sufficient to treat the gas as a thermodynamic ensemble and considering individual collision events is not necessary, the virial expansion and RDF-based methods for computing the average spin interactions of the gas are accurate and computationally efficient, and thus can be recommended.
\item The conventional classification of collision events into purely binary/transient collisions and vdW complexes is qualitatively or semi-quantitatively sufficient because the MBS and PS events contribute only a small fraction to the macroscopically observable properties of the gas. However, for high-precision applications such as gas-phase quantum sensing and magnetometry, these intermediate categories may become important and should be accounted for in order to capture the full collision dynamics and the resulting spin physics of the gas.
\item When individual collision events are important, the ability to distinguish between 
the qualitatively different collision categories is crucial because they correspond to very different
spin interactions of the involved atoms and thus have a significant impact on the
spin dynamics occurring during the collisions. This is particularly the case for SEOP
and gas-phase spin relaxation.
\end{itemize}

\section{Conclusions}

\noindent We have introduced an algorithm that classifies 
collision
events occurring in the molecular dynamics 
of atomic gases into two-body
scattering (TBS), multi-body scattering (MBS), perturbed scattering (PS), and
vdW complexes.
The algorithm uses only the interatomic distances and the position of the 
potential energy
minimum, with no criteria on the event lifetimes.
In Xe gas at 293~K and 1~atm, the MBS and PS events, which are conventionally
counted as binary collisions and not recognized as distinct collision categories,
make up roughly 7\% of all events.
The average lifetimes range from 3.6~ps for TBS events to 156~ps for vdW
complexes, and the latter typically interact with several third atoms 
during the event lifetime.

For the $^{129}$Xe chemical shift and the $^{129}$Xe-$^{131}$Xe spin-spin
coupling, 
the averages from virial expansion, 
radial distribution function, and explicit sampling of the trajectory
all agree within the statistical uncertainty, as expected at low 
density. 
However, 
among these methods only 
the
explicit average can resolve the contributions from the different collision categories.
In the present simulations, at any given time, 
only 1.2\% of the Xe atoms participate in a vdW
event, but these atoms account for about one third of 
the average
NMR chemical shift and spin-spin coupling.
Hence, the virial expansion and the RDF suffice when only the ensemble average
is needed, whereas the classification is useful
when individual collisions
govern the spin dynamics, 
such 
as in spin-exchange optical pumping hyperpolarization.
The MBS and PS events contribute much less
than the TBS and vdW events
to the average observables, but they 
can become important in
high-precision applications.

The classification applies as such to other atomic gases and gas mixtures.
We are currently investigating how the collision dynamics and the resulting
spin interactions depend on temperature, pressure, and gas composition.
In ongoing work, we also use the classification 
for a detailed analysis of
spin relaxation in
atomic gases
and of the collision
dynamics and spin interactions in realistic simulations of SEOP gas mixtures.

\begin{acknowledgments}
Financial support has been obtained from the University of Oulu (Kvantum Institute) and the Research Council of Finland
(projects 361326 and 351357). 
PH is grateful for funding from University of
Oulu graduate school (UniOGS), the Finnish Cultural
Foundation and the Emil Aaltonen Foundation.
Computational resources due to CSC---IT Center for Science (Espoo, Finland) were used.
\end{acknowledgments}

\section*{Data availability}
\noindent The \texttt{gaspin} software used to identify and classify the collision events is openly available~\cite{Hilla_2026_gaspin_Zenodo}.
The MD trajectories and the analysis scripts that support the findings of this article are 
available from the authors upon reasonable request.

\section*{AI use disclosure}
\noindent The AI assistant Claude (Claude Sonnet 5.5 and
Claude Opus 5.5, Anthropic) was used to develop and check the analysis code and
figures, to run and verify data analysis, to search for and check literature,
and to draft, check, and polish parts of the text.
The authors directed this work, as well as reviewed and verified the output, and take full
responsibility for the content of the paper.

\appendix

\section{Quantum-chemical calculations}
\label{app:qc}

\noindent The nuclear shielding $\sigma(R)$ and the spin-spin coupling $J(R)$ 
as a function of the interatomic distance $R$ in
the Xe dimer were obtained with the
following protocol.
\begin{itemize}

  \item[1.] The properties were computed at the non-relativistic (NR)
  coupled-cluster (CC) level of theory, CCSD(T) for $\sigma$ and CCSD for $J$,
  for three interatomic distances $R = 3.378$, $4.378$,
  and $6.378$~\AA, corresponding to the energy minimum obtained
  from $V(R)$ at $4.378$ \AA,
  and to two offset points at $-1$ and $+2$ \AA\ from the minimum.
  The perturbative triples were deliberately not included in the $J$ calculations, because of the triplet
  instability problem~\cite{2009_Auer_ChemPhys_Orbital_instabilities_and_spin-symmetry_breaking_in_coupled-cluster_calculations_of_indirect_nuclear_spin-spin_coupling_constants}.
  The calculations were performed on the CFOUR software~\cite{2020_Matthews_JChemPhys_Coupled-cluster_techniques_for_computational_chemistry_The_CFOUR_program_package}.

  \item[2.] The properties were then computed at the same three
  distances using NR density functional theory (DFT)
  on the Dalton software~\cite{2014_Aidas_WIREsComputMolSci_The_Dalton_quantum_chemistry_program_system}.
  The calculations were repeated for a set of different
  exchange-correlation (XC) functionals:
  BLYP~\cite{1988_Becke_PRA_Density-functional_exchange-energy_approximation_with_correct_asymptotic_behavior,Lee_PRB_1988_Development_of_the_Colle-Salvetti_correlation-energy_formula_into_a_functional_of_the_electron_density}, B3LYP~\cite{1993_Becke_JCP_Density-functional_thermochemistry._III._The_role_of_exact_exchange,Lee_PRB_1988_Development_of_the_Colle-Salvetti_correlation-energy_formula_into_a_functional_of_the_electron_density,1994_Stephens_JPhysChem_Ab_Initio_Calculation_of_Vibrational_Absorption_and_Circular_Dichroism_Spectra_Using_Density_Functional_Force_Fields}, BHandHLYP~\cite{Becke_JCP_1993_A_new_mixing_of_Hartree-Fock_and_local_density-functional_theories,Lee_PRB_1988_Development_of_the_Colle-Salvetti_correlation-energy_formula_into_a_functional_of_the_electron_density}, CAM-B3LYP~\cite{2004_Yanai_ChemPhysLett_A_new_hybrid_exchange-correlation_functional_using_the_Coulomb-attenuating_method_CAM-B3LYP}, PBE~\cite{1996_Perdew_PhysRevLett_Generalized_Gradient_Approximation_Made_Simple},
  PBE0~\cite{Perdew1996PBE,1999_Adamo_JChemPhys_Toward_reliable_density_functional_methods_without_adjustable_parameters_The_PBE0_model}, PBE40 and PBE50~\cite{Perdew1996PBE,1999_Adamo_JChemPhys_Toward_reliable_density_functional_methods_without_adjustable_parameters_The_PBE0_model}.
  In the latter two functionals, the exact-exchange admixture of PBE0 was raised from the standard 25\% to 40\% and 50\%, respectively.
  To determine the best agreement with the CC data
  in the context of the present work, we
  defined the following
  radial-probability weighted
  figure of merit (FOM),
  \begin{equation}
    \begin{split}
      \text{FOM}_{A, \text{XC}} = \sum_{i=1}^3 \,\ & p_{\text{B}}(R_i, T) R_i^2
      \\
      & \times
      \left|A_{\text{XC}}(R_i) - A_{\text{CC}}(R_i)\right|,
    \end{split}
  \end{equation}
  for the isotropic, $A_\text{iso} = (A_\parallel + 2 A_\perp)/3$, and anisotropic, $\Delta A = A_\parallel - A_\perp$,
  components of the two tensors, $A = \sigma_\text{iso}, \Delta\sigma, J_\text{iso}, \Delta J$, and each XC functional.
  Here, $p_{\text{B}}(R; T) = \exp[-V(R)/k_\text{B} T]$ is the Boltzmann factor of Eq.~(\ref{eq:boltzmann}).
  The sum runs over the three interatomic
  distances $R_i$, and $T = 293$~K is the temperature of the MD simulations.
  PBE50 gives the smallest FOM for $\sigma_\text{iso}$, $\Delta\sigma$ and $\Delta J$, and the second smallest
  for $J_\text{iso}$, after PBE40. PBE50 was therefore used throughout
  as the single best-performing,
  presently tried
  XC functional.
  Only the isotropic parts are needed in the present work, whereas the anisotropies will be used in a
  forthcoming study of spin relaxation in Xe gas.

  \item[3.] The property curves $A(R)$ were then computed at the
  NR-CC and NR-DFT/PBE50 levels of theory, as well as at the
  relativistic four-component (4c) DFT/PBE50 level using the
  Dirac-Coulomb Hamiltonian, for 26 interatomic distances
  $R = 3.0$--$10.0$~\AA\ (see Table~\ref{tab:property_curves}).
  The relativistic DFT calculations
  were performed on the ReSpect software~\cite{respect_review}.

  \item[4.] Finally, the CC level property curves, with relativistic
  corrections added {\it via} the DFT/PBE50 calculations, were obtained as
  \begin{equation}
  A(R) = A_{\text{CC}}(R) +
  \left[A^\text{4c}_{\text{PBE50}}(R) - A^\text{NR}_{\text{PBE50}}(R)\right].
  \end{equation}
  This approach is based on the assumption that the relativistic correction to
  the property is well described at the DFT level~\cite{Hanni_JCP_2007_Relativistic_effects_in_the_intermolecular_interaction-induced_nuclear_magnetic_resonance_parameters_of_xenon_dimer,han17}.
\end{itemize}
In all calculations, the completeness-optimized~\cite{man06} MHA-4f basis
set~\cite{Vaara_JCP_2013_Nuclear_spin-spin_coupling_in_a_van_der_Waals-bonded_system__Xenon_dimer,han17,Roukala_JACS_2015_Encapsulation_of_Xenon_by_a_Self-Assembled_Fe4L6_Metallosupramolecular_Cage},
which was designed to give results close to the basis-set limit for the 
Rb-Xe and Xe$_2$ dimers, was used.
The shielding curve was corrected for the basis-set superposition error 
(BSSE)
with the counterpoise method~\cite{1970_Boys_MolPhys_The_calculation_of_small_molecular_interactions_by_the_differences_of_separate_total_energies_Some_procedures_with_reduced_errors}.
This correction is large, raising the virial CS at 292.3~K from 0.424 to 0.599~ppm/amagat, which reflects a large basis-set superposition error of the MHA-4f basis set for the perpendicular shielding component. With the correction, the CS is 9.6\% above the experimental value of 0.547~ppm/amagat~\cite{Jameson_JChemPhys_1973_Temperature_and_density_dependence_of_129Xe_chemical_shift_in_xenon_gas}. 
Refined calculations using a basis set with a smaller 
BSSE
are left for future work.

The property values at $R = 10.0$~\AA\ were taken as the isolated-atom reference and subtracted.
The $^{129}$Xe-$^{129}$Xe coupling was computed and scaled to the $^{129}$Xe-$^{131}$Xe pair by the ratio of the
gyromagnetic ratios of the isotopes, $\gamma_{131}/\gamma_{129} = -0.2964$.
The resulting values are listed in Table~\ref{tab:property_curves}.
To evaluate the properties at arbitrary $R$ for the averaging over the MD trajectory, the data points were
interpolated with cubic splines, and the properties were set to zero beyond 10.0~\AA.
Beyond about 6~\AA, the curves are not 
entirely
smooth. $\delta(R)$ changes sign near 7~\AA\ and stays slightly negative, by at most 0.03~ppm, and $J(R)$ changes sign near 5.5~\AA\ and has a bump of 0.33~Hz at 6.4~\AA, whereas Vaara \textit{et al.} found a monotonically decaying, negative $^{129}$Xe-$^{131}$Xe coupling
at the 4c B3LYP level~\cite{Vaara_JCP_2013_Nuclear_spin-spin_coupling_in_a_van_der_Waals-bonded_system__Xenon_dimer}. These 
present
features are most likely numerical: they are small differences of large values (0.03~ppm is $5 \times 10^{-6}$ of the isolated-atom shielding of 5636~ppm), at the level of the convergence attainable with the large and nearly linearly dependent MHA-4f basis set, and the coupling curve, unlike the shielding, is not counterpoise-corrected. The effect 
of these details
on the overall results is small, since distances $R \geq 6$~\AA\ 
only
contribute 0.2\% to $\delta_\text{v}$ and 1.5\% to $\bar{J}_\text{v}$.

\begin{table}[t]
\centering
\caption{Isotropic part and anisotropy of the nuclear shielding of $^{129}$Xe and of the
$^{129}$Xe-$^{131}$Xe spin-spin coupling in the Xe dimer as functions of the interatomic distance $R$, relative
to the values at $R = 10.0$~\AA.}
\label{tab:property_curves}
\begin{tabular}{rrrrr}
\hline
$R$ (\AA) & $\sigma_\text{iso}$ (ppm) & $\Delta\sigma$ (ppm) & $J_\text{iso}$ (Hz) & $\Delta J$ (Hz) \\
\hline
 3.0 & $-585.538$ & 908.970 & $-581.916$ & $-552.143$ \\
 3.2 & $-406.849$ & 632.262 & $-341.889$ & $-431.714$ \\
 3.4 & $-277.319$ & 431.385 & $-197.248$ & $-315.670$ \\
 3.6 & $-185.497$ & 288.922 & $-112.129$ & $-219.644$ \\
 3.8 & $-121.837$ & 190.141 & $-62.974$ & $-146.960$ \\
 4.0 & $-78.571$ & 123.051 & $-34.732$ & $-95.343$ \\
 4.2 & $-49.860$ & 78.549 & $-18.777$ & $-60.067$ \\
 4.4 & $-31.912$ & 50.692 & $-10.432$ & $-37.479$ \\
 4.6 & $-19.054$ & 30.799 & $-5.175$ & $-22.327$ \\
 4.8 & $-11.478$ & 19.019 & $-3.017$ & $-13.913$ \\
 5.0 & $-6.800$ & 11.711 & $-1.390$ & $-8.149$ \\
 5.2 & $-3.930$ & 7.205 & $-0.368$ & $-4.482$ \\
 5.4 & $-2.242$ & 4.488 & $-0.350$ & $-3.300$ \\
 5.6 & $-1.248$ & 2.873 & 0.011 & $-1.835$ \\
 5.8 & $-0.684$ & 1.913 & 0.173 & $-0.945$ \\
 6.0 & $-0.407$ & 1.391 & 0.068 & $-0.909$ \\
 6.4 & $-0.131$ & 0.811 & 0.333 & $-0.333$ \\
 6.8 & $-0.034$ & 0.539 & 0.052 & $-0.283$ \\
 7.2 & 0.006 & 0.371 & 0.028 & $-0.201$ \\
 7.6 & 0.021 & 0.264 & 0.011 & $-0.155$ \\
 8.0 & 0.026 & 0.180 & 0.003 & $-0.109$ \\
 8.4 & 0.019 & 0.141 & 0.001 & $-0.080$ \\
 8.8 & 0.014 & 0.087 & 0.004 & $-0.050$ \\
 9.2 & 0.009 & 0.036 & 0.010 & $-0.030$ \\
 9.6 & 0.000 & 0.012 & 0.002 & $-0.012$ \\
10.0 & 0.000 & 0.000 & 0.000 & 0.000 \\
\hline
\end{tabular}
\end{table}

\begin{figure*}[t]
\centering
\includegraphics[width=0.85\textwidth]{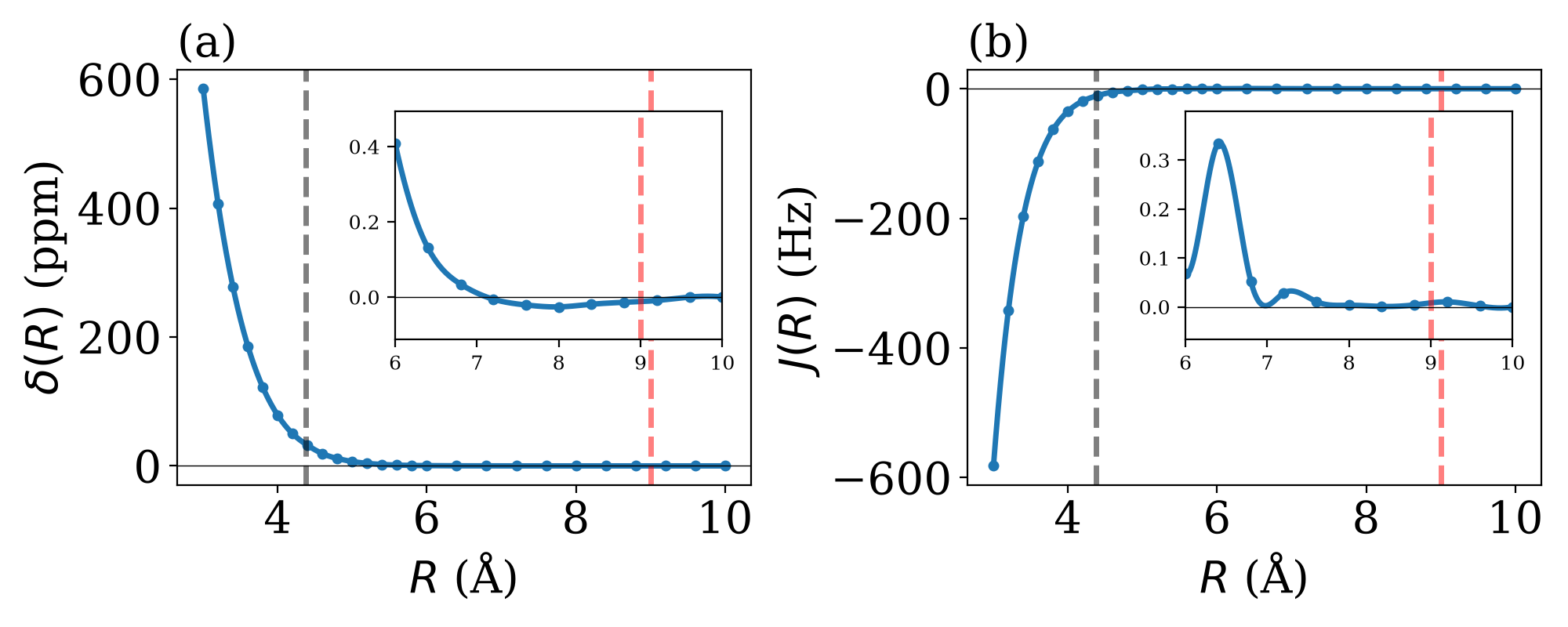}
\caption{(a) Chemical shift $\delta(R) = -\sigma_\text{iso}(R)$ of $^{129}$Xe and (b) $^{129}$Xe-$^{131}$Xe
spin-spin coupling $J(R)$ of the Xe dimer as functions of the interatomic distance $R$, relative to the values at
$R = 10.0$~\AA. The points are the data of Table~\ref{tab:property_curves}, and the lines are the cubic splines used
in the averaging. The insets magnify the region $R \geq 6$~\AA. The black dashed line marks the minimum
$R_\text{e} = 4.378$~\AA\ of the interatomic potential, and the red dashed line the cutoff distance
$R_c = 9.0$~\AA\ of the collision events. Beyond $R_c$, $|\delta|$ and $|J|$ are at most 0.012~ppm and
0.010~Hz.}
\label{fig:property_curves}
\end{figure*}

\section{Molecular dynamics simulations}
\label{app:md}

\noindent The MD simulations were carried out with the LAMMPS simulation package~\cite{Thompson2022}. The system
consisted of 250 Xe atoms with the natural-abundance weighted atomic mass of 131.293 amu, in a cubic box with
periodic boundary conditions in all three spatial directions. The Xe-Xe interactions were described by the
\textit{ab initio} potential energy curve of Hellmann \textit{et al.}~\cite{Hellmann2017}, which was tabulated
for the simulations.

The initial configuration was equilibrated in the $NPT$ ensemble at a target temperature of 293~K and an
external pressure of 1.0~atm, using a Nos\'e--Hoover thermostat and barostat.
The system was then relaxed in the $NVT$ ensemble at 293~K for 1~ns with a time step of 1.0~fs, and then run in the
 $NVE$ ensemble for 1.0~ns to check the energy conservation and thermodynamic stability. The $NVE$ production run of
50~ns started from the equilibrated configuration of the $NVE$ run. Atomic coordinates and velocities were
recorded every 25~fs, and thermodynamic quantities were averaged and recorded every 1.0~ps.

The production run has a box edge of 214.77~\AA, which corresponds to a number density of
$2.52 \times 10^{19}$~cm$^{-3}$ (0.939~amagat). The average temperature is 292.3~K, and the pressure computed
from the virial theorem is 0.996~atm.

\section{Category decomposition of the average property}
\label{app:decomposition}

\noindent Eq.~(\ref{eq:average_md}) writes the average of a property $A$ as a sum over the collision event categories.
This appendix shows that the decomposition is exact, and which average $\langle A_c \rangle$ it requires.
The argument holds for any property averaged over atom-frames and any classification of the atom-frames into mutually exclusive classes.

Consider 
an MD simulation
trajectory of $N_{\text{Xe}}$ atoms and $F$ frames, and let $a_i(t_k)$ be the value of the property for reference atom $i$ in frame $k = 1, \ldots, F$, taken at 
time $t_k$.
It equals $A_0$ for an isolated atom and the sum over the partners within the cutoff distance $R_c$ otherwise.
The 
macroscopic
observable $A_\text{MD}$ is the average over all atoms and frames,
\begin{equation}
  \label{eq:app_total_average}
  A_\text{MD} = \frac{1}{N_{\text{Xe}} F}\sum_{i=1}^{N_{\text{Xe}}}\sum_{k=1}^{F} a_i(t_k).
\end{equation}
Each atom-frame $(i,k)$ belongs to exactly one class, either isolated or a single 
collision 
category $c$, because each frame of a reference atom belongs to at most one event.
Let $n_c$ be the 
total
number of atom-frames in category $c$.
Then the equilibrium fraction of Eq.~(\ref{eq:feq}) is $f_c = n_c/(N_{\text{Xe}} F)$, and we define
\begin{equation}
  \label{eq:app_category_average}
  \langle A_c \rangle = \frac{1}{n_c}\sum_{(i,k)\,\in\, c} a_i(t_k),
\end{equation}
which is 
the mean over all frames of all events of the category. Grouping the sum in Eq.~(\ref{eq:app_total_average}) by class gives
\begin{equation}
  \label{eq:app_decomposition}
  A_\text{MD} = f_0 A_0 + \sum_c f_c \langle A_c \rangle,
\end{equation}
which is Eq.~(\ref{eq:average_md}). The decomposition is thus an identity and does not assume that $A$ is uncorrelated with the event duration (see below).
The assumption enters only through the choice of $\langle A_c \rangle$, which must be the time-weighted average of Eq.~(\ref{eq:app_category_average}).

To see the difference to an average over 
individual
events, let event $e$ of category $c$ have the lifetime $\tau_e = n_e \Delta t$, where $n_e$ is the number of 
frames in the event
and $\Delta t$ the spacing of the frames. 
The mean
value over the event $e$ is $\langle a \rangle_e = n_e^{-1}\sum_{k\in e} a_e(t_k)$, where $a_e$ is the value of the property for the reference atom of the corresponding event.
Let $\langle\cdot\rangle_\text{ev}$ be the 
mean over the $M_c$ different events of the category. Then
\begin{equation}
  \label{eq:app_time_weighted}
  \langle A_c \rangle = \frac{\sum_e \tau_e \langle a \rangle_e}{\sum_e \tau_e} = \frac{\langle \tau\, \langle a \rangle_e \rangle_\text{ev}}{\langle \tau \rangle_\text{ev}},
\end{equation}
whereas the mean of the event averages is
\begin{equation}
  \label{eq:app_event_average}
  \langle A_c \rangle_\text{ev} = \frac{1}{M_c}\sum_e \langle a \rangle_e = \big\langle \langle a \rangle_e \big\rangle_\text{ev}.
\end{equation}
It follows that the two averages differ by
\begin{equation}
  \label{eq:app_covariance}
  \langle A_c \rangle - \langle A_c \rangle_\text{ev} = \frac{\operatorname{Cov}_\text{ev}(\tau, \langle a \rangle_e)}{\langle \tau \rangle_\text{ev}}.
\end{equation}
Here $\operatorname{Cov}_\text{ev}(\tau, \langle a \rangle_e) = \langle \tau\, \langle a \rangle_e \rangle_\text{ev} - \langle \tau \rangle_\text{ev} \langle \langle a \rangle_e \rangle_\text{ev}$ is the covariance 
(unnormalized correlation) 
of the lifetime and the event mean over the events. 
It is positive if the longer-lived events tend to have larger event means, negative if they tend to have smaller ones, and zero if the lifetime and the event mean are uncorrelated.
Thus the time-weighted average 
would exceed
the event average if the longer-lived events have the larger property values.

Because 
the total number of atom-frames in category $c$ is
$n_c = M_c \langle \tau \rangle_\text{ev}/\Delta t$, the equilibrium fraction becomes $f_c = M_c \langle \tau \rangle_\text{ev}/(N_{\text{Xe}} t_\text{traj})$ with the 
trajectory duration $t_\text{traj} = F\Delta t$, and it already carries the lifetime weight.
If $\langle A_c \rangle_\text{ev}$ were used in Eq.~(\ref{eq:app_decomposition}) instead, the contribution of the category would 
have an error of 
$M_c\operatorname{Cov}_\text{ev}(\tau, \langle a \rangle_e)/(N_{\text{Xe}} t_\text{traj})$.
Importantly, this
error vanishes only if the event mean $\langle a \rangle_e$ is uncorrelated with the lifetime, which is not guaranteed, for example when long-lived events are also the more tightly bound ones.
With the time-weighted average, the contribution is
\begin{equation}
  \label{eq:app_contribution}
  f_c \langle A_c \rangle = \frac{M_c}{N_{\text{Xe}} t_\text{traj}}\, \big\langle \tau\, \langle a \rangle_e \big\rangle_\text{ev},
\end{equation}
and no covariance term appears. This is the average used for all category averages in the present work.

\bibliography{ph_references}%

\end{document}